# A thermally activated Josephson junction probabilistic bit and its computational applications

Xin Zhang[1,*], Yaqiang Chai[2,*], Hailing Liu[1,*], Yunlong Yu[1,*], Chen Li[1], Jinzhe Jiang[1], Xiaoyu Li[3], Desheng Zheng[3,4], Patrick Siu-Ying Hung[5], Lianfu Wei[2,#], Yaqian Zhao[1,#]

1. IEIT SYSTEMS Co., Ltd., Jinan, China.
2. College of Information Science and Technology, Southwest Jiaotong University, Chengdu, China
3. Kash Institute of Electronics and Information Industry, Kash, China
4. School of Computer Science and Software Engineering, Southwest Petroleum University, Chengdu, China
5. City University of Hong Kong, Hong Kong SAR, China

[*]These authors contributed equally

#corresponding author: lfwei@swjtu.edu.cn; zhaoyaqian@ieisystem.com

## Abstract

Probabilistic computing uses programmable probabilistic bits (p-bits) to enable probabilistic sampling and stochastic state evolution. It offers a new computational paradigm for combinatorial optimization, scientific computing and neural networks. However, existing p-bit devices still face several challenges, including complex device structures, limited precision in probability control and high overhead for large-scale integration. Here we demonstrate a thermally activated p-bit based on a superconducting Al/AlOx/Al Josephson junction. Thermal fluctuations induce stochastic phase dynamics that drive random switching between the zero-voltage superconducting state and the finite-voltage state. The bias current enables continuous tuning of the occupation probabilities of both states. By analyzing stochastic voltage responses, state dwell times and bidirectional transition rates under different bias conditions, we reveal how the bias current regulates the state occupation probabilities. The device exhibits a stable sigmoidal probability response across observation windows of 2, 20 and 200 ms, with the output probability continuously tunable from 0.0040 to 0.9938. Using time-division multiplexing, we employ a single physical p-bit to update the states of multiple logical p-bits. We experimentally demonstrate integer factorization, the numerical solution of the Poisson equation and reservoir computing, illustrating the versatility of the device across different computational tasks. This work establishes a link between the stochastic dynamics of Josephson junctions and programmable probabilistic computing. By combining stochastic state generation and a nonlinear probability response in a single Josephson junction, our approach offers a new route towards scalable superconducting probabilistic computing hardware.

## 1. Introduction

Many tasks in artificial intelligence, combinatorial optimization and scientific computing require sampling in high-dimensional state spaces, probabilistic inference or the estimation of complex probability distributions[1–3]. Conventional digital architectures use deterministic logic circuits to evaluate probabilistic models. They generate random numbers and compare numerical values to update states stochastically[4,5]. Large-scale sampling and frequent state updates can therefore incur substantial costs in computation, data transfer and energy consumption[6]. The intrinsic stochastic dynamics of physical devices can generate samples and drive state evolution directly. This approach could help make probabilistic computers more efficient and scalable[7,8].

The basic unit of probabilistic computing is the probabilistic bit (p-bit). A conventional bit has a deterministic output. A p-bit switches randomly between two states, and an external input controls the probability of each state[9]. For an ideal p-bit with output $m_i \in \{0,1\}$, the conditional probability of the positive state is usually written as

$$P(m_i = 1 \mid h_i) = \frac{1}{1+\exp(-2\beta h_i)}. \tag{1}$$

Here, $h_i$ is the effective input and $\beta$ is the response parameter of probability controls. Programmable couplings between p-bits can form a network, in which the states of different nodes become statistically correlated during sampling[10]. These enables realize constraint solving, stochastic optimisation and probabilistic inference[2,9,11].

Several types of hardware can implement p-bits. Devices based on magnetic tunnel junctions use thermal fluctuations of the magnetic moment to generate binary outputs[12–14]. Ferroelectric tunnel junctions and other stochastic electronic devices use random resistance switching or polarisation dynamics to produce probabilistic outputs[7,15,16]. Experiments have demonstrated the potential of physical p-bits for probabilistic logic and optimisation[4,17]. However, it still remains challenging in developing large-scale systems, which is to balance precise control, high effective sampling rates and ease of system integration[18,19].

Josephson-related stochastic dynamics have also been exploited for random-number generation, including thermal-noise-based SFQ circuits[20], pulse-induced stochastic switching of Josephson weak links[21], and inductor-less bistable Josephson-junction circuits[22]. These studies primarily focused on random-bit generation and switching statistics, rather than on using a calibrated, continuously tunable two-state occupation probability to drive probabilistic computations.

Here we propose a p-bit that uses stochastic escape and retrapping in a Josephson junction. The phase dynamics of the junction can be described as the motion of a phase particle in a tilted periodic potential[23]. Thermal fluctuations can drive the particle over the barrier of a local potential well[24], the junction then develops a finite voltage, which we assign to the +1 state. When a potential well recaptures the particle, the junction returns to the zero-voltage superconducting state[25,26], which we assign to the −1 state. The bias current changes the tilt of the potential and the height of the escape barrier. It therefore controls escape and retrapping, then continuously tunes the occupation probabilities of the two states. This mechanism gives rise to a nonlinear relation between bias current and output probability. This physical mechanism enables a Josephson junction to generate random states and provide a programmable probability response. It offers a new approach to implementing probabilistic computing device.

Thermally activated escape, phase diffusion and retrapping in Josephson junctions have been studied extensively[25,27,28]. How to use these processes for programmable probabilistic computing remains less clear. From a computational perspective, a p-bit must be able to switch randomly between two states. It must also provide a controllable and calibratable relationship between the input and the output probability and support efficient sampling within a finite observation time. Therefore, two key questions need to be addressed for probabilistic computing with Josephson junctions. The first is how to use the two-state stochastic dynamics of a Josephson junction to achieve a programmable probability response. The second is how state persistence and sampling window length affect the accuracy of probability estimation and sampling efficiency.

To address these questions, we designed and fabricated an Al/AlOx/Al Josephson junction. We first investigated the device structure, the conditions for thermal activation and the physical basis of p-bit operation. We then quantitatively characterized the stochastic dynamics of the device by analyzing voltage time series, dwell time distributions and effective transition rates at different bias currents. This analysis revealed the relationship between stochastic state transitions and the probability response. We further measured the probability response over different observation windows to evaluate the effect of finite observation time on the accuracy of probability estimation. We also established a quantitative calibration between the bias current and the output probability to enable programmable probability control. Finally, we used time-division multiplexing to sequentially update multiple logical p-bits with a single physical p-bit. We conducted experiments on integer factorization, Poisson equation solving and reservoir computing, which demonstrate the generalization of the p-bit device as a computing unit for different computational tasks.

In summary, this work establishes a link between the stochastic dynamics of Josephson junctions and probabilistic computing. By characterising the stochastic dynamics of the device, calibrating its probability response and conducting computational experiments, we demonstrate its feasibility as a basic unit of probabilistic computing. Our approach directly uses the thermally driven stochastic dynamics of the Josephson junction to generate random states and produce a nonlinear probability response. Josephson junctions have a compact structure, benefit from well-established micro- and nanofabrication techniques and offer the potential for integration into large arrays. These advantages provide a new route towards highly integrated and scalable superconducting hardware for probabilistic computing.

## 2. Results

### 2.1 Device structure and principle of thermally activated switching

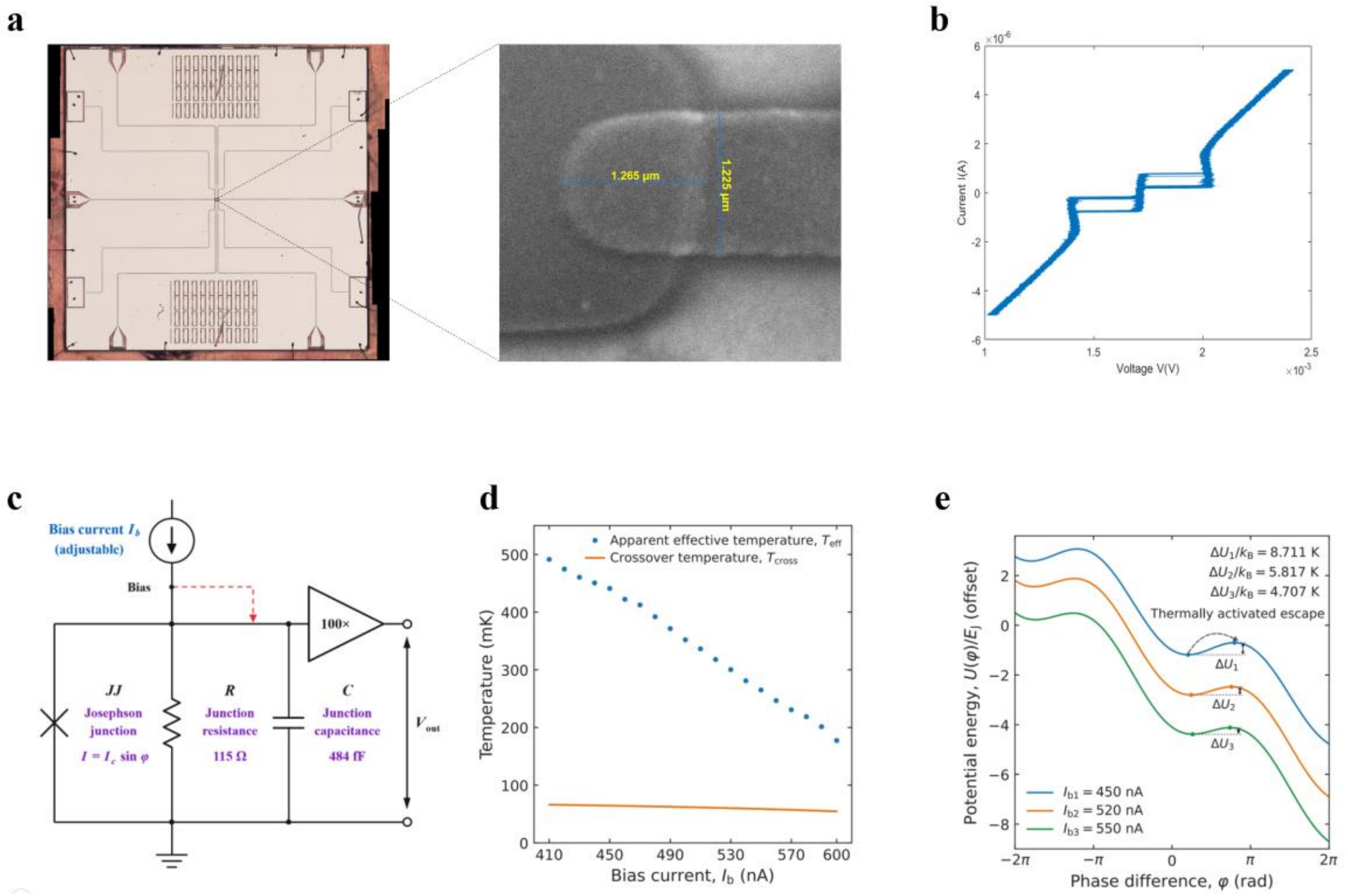

**Fig.** 1 | Structure and principle of the Josephson junction p-bit. **a**, Optical micrograph of the chip and SEM of the junction. **b**, Current–voltage ($I$–$V$) characteristic. **c**, Equivalent circuit of the RCSJ model and voltage readout circuit. The bias current $I_b$ controls stochastic switching. A voltage amplifier reads out the signal. **d**, Apparent effective noise temperature and crossover temperature as functions of bias current. **e**, Phase potential energy at different bias currents, calculated using the RCSJ model (washboard potential).

We fabricated an Al/AlOx/Al Josephson junction using micro- and nanofabrication techniques (see Methods section). Figure 1a shows an optical micrograph of the chip and a SEM image of the junction. The junction area was approximately $1.55 \mu m^2$ and the oxide layer was approximately 2nm thick. The device worked at 31mK. Figure 1b shows the measured $I$–$V$ curve. Note that the zero-voltage branch is shifted away from $V = 0$ along the horizontal axis due to a voltage offset introduced by the measurement circuit.We obtained a forward switching current of approximately 0.75μA, a retrapping current of $I_r \approx 0.25\ \mu\text{A}$ and a normal-state resistance of approximately 115Ω. We used the switching current to approximate the intrinsic critical current $I_c$ and the normal-state resistance to approximate the effective damping resistance $R$. We used the retrapping and critical currents to estimate the effective junction capacitance[25,29] (Supplementary Note S1.1),

$$C \approx \frac{\Phi_0}{2\pi I_c R^2} \left(\frac{4I_c}{\pi I_r}\right)^2. \tag{2}$$

Substitution gives $C \approx 484\ \text{fF}$. As shown in Fig. 1c, an external programmable current source supplies the bias current $I_b$. The voltage across the junction serves as the output. We varied the bias current from 400 to 600nA. The resistively and capacitively shunted junction (RCSJ) model describes the phase dynamics in the presence of damping and noise[29–31] as

$$\frac{\Phi_0 C}{2\pi} \ddot{\varphi} + \frac{\Phi_0}{2\pi R} \dot{\varphi} + I_c \sin\varphi = I_b + I_n(t). \tag{3}$$

Here, $\Phi_0 = h/(2e)$, $C$ is the effective junction capacitance (484fF), $R$ is the effective damping resistance (115Ω) and $I_c$ is the critical current ($750nA$). The superconducting phase difference is $\varphi$, and $I_n(t)$ is the noise current. These dynamics are equivalent to the stochastic motion of a phase particle in a tilted periodic potential. For a forward bias in the range $0 < I_b < I_c$, the barrier for forward escape of the phase particle (Supplementary Note S1.2)[32] is

$$\Delta U(I_b) = 2E_J\left[\sqrt{1 - i^2} - i\arccos i\right]. \tag{4}$$

The Josephson junction energy is $E_J = \Phi_0 I_c/(2\pi)$. For $I_c \approx 0.75\,\mathrm{\mu A}$, we obtain $E_J \approx 2.47 \times 10^{-22}\,\mathrm{J}$ ($E_J/k_B \approx 17.88\,\mathrm{K}$). The normalised bias current is $i = I_b/I_c$. In the classical high-barrier limit, the thermally activated escape rate is given by[32–34]

$$\Gamma_{\mathrm{esc}} = a_{\mathrm{TA}} \frac{\omega_p}{2\pi} \exp\left[-\frac{\Delta U}{k_B T_{\mathrm{eff}}}\right]. \tag{5}$$

Here, $T_{\mathrm{eff}}$ is the effective noise temperature, $\omega_p$ is the bias-dependent plasma angular frequency, $a_{\mathrm{TA}}$ is the damping correction factor, and $Q$ is the quality factor at the operating point. The last three quantities are given by $\omega_p = \sqrt{\frac{2\pi I_c}{\Phi_0 C}}(1 - i^2)^{1/4}$, $a_{\mathrm{TA}} = \sqrt{1 + \frac{1}{4Q^2}} - \frac{1}{2Q}$ and $Q = \omega_p RC$, respectively. For bias currents of 410–600nA, we obtain $\omega_p/(2\pi) = 8.46\text{–}9.99\,\mathrm{GHz}$, $Q = 2.96\text{–}3.49$ and $a_{\mathrm{TA}} = 0.845\text{–}0.867$.

Taking the bias current and damping effects into account, we can estimate the crossover temperature (Supplementary Note S1.3)[32,35,36] as

$$T_{\mathrm{cross}} = \frac{\hbar\omega_p}{2\pi k_B}\left(\sqrt{1 + \frac{1}{4Q^2}} - \frac{1}{2Q}\right). \tag{6}$$

We use the measured transition rate $\Gamma_{01}$ from the low-voltage state to the high-voltage state as an estimate of the effective escape rate. Inverting Eq. (5) gives the apparent effective noise temperature

$$T_{\mathrm{eff}} = \frac{\Delta U}{k_B \ln\left(\frac{a_{\mathrm{TA}}\omega_p}{2\pi\Gamma_{01}}\right)}. \tag{7}$$

For bias currents of approximately 410–600nA, Eq. (6) gives $T_{\mathrm{cross}} = 54.61\text{–}66.19\,\mathrm{mK}$. We extracted the effective transition rate at each bias current from the measured voltage trace (The raw data are available as described in the Data and code availability section). Substituting these rates into Eq. (7) gives $T_{\mathrm{eff}} = 177.43\text{–}491.45\,\mathrm{mK}$. Figure 1d compares $T_{\mathrm{cross}}$ and $T_{\mathrm{eff}}$ across the bias range. Near the midpoint of the probability response, $I_b \approx 520\,\mathrm{nA}$, $\omega_p/(2\pi) \approx 9.28\,\mathrm{GHz}$, $a_{\mathrm{TA}} \approx 0.858$ and $\Gamma_{01} = 89.80\,\mathrm{Hz}$. The corresponding temperatures are $T_{\mathrm{cross}} \approx 60.73\,\mathrm{mK}$ and $T_{\mathrm{eff}} \approx 317.91\,\mathrm{mK}$. The apparent effective noise temperature is 5.23 times the crossover temperature. This result is consistent with phase escape driven by classical fluctuations as the origin of stochastic switching. External noise and non-equilibrium fluctuations can also contribute to the effective noise temperature[37,38].

Figure 1e shows the tilted washboard potential curves calculated using the RCSJ model. The effective potential consists of a periodic term arising from Josephson junction energy and a linear term introduced by the external bias current[23,32]. Increasing the bias current steepens the tilt and lowers the barrier to forward escape. This changes the probability that the phase particle will leave the trapped state and enter the escape state. Under suitable bias, damping and noise conditions, repeated escape and retrapping cause the junction to switch randomly between the zero-voltage and finite-voltage states[25,26]. This process forms the physical basis of the programmable p-bit.

We controlled the output probability by adjusting the bias current with a programmable current source. The readout circuit recorded the voltage across the junction. We assigned the low- and high-voltage levels to logic states 0 and 1, respectively. The binary state is defined as

$$s(t) = \begin{cases} 0, & V(t) < V_{\mathrm{th}}, \\ 1, & V(t) \geq V_{\mathrm{th}}. \end{cases} \tag{8}$$

Here, $V_{\mathrm{th}}$ is the state discrimination threshold determined by the measured voltage levels and measurement noise. Based on the experimental results presented in Section 2.2, we set $V_{\mathrm{th}} = 16\,\mathrm{mV}$.

## 2.2 Experimental characterization of bias-dependent switching dynamics

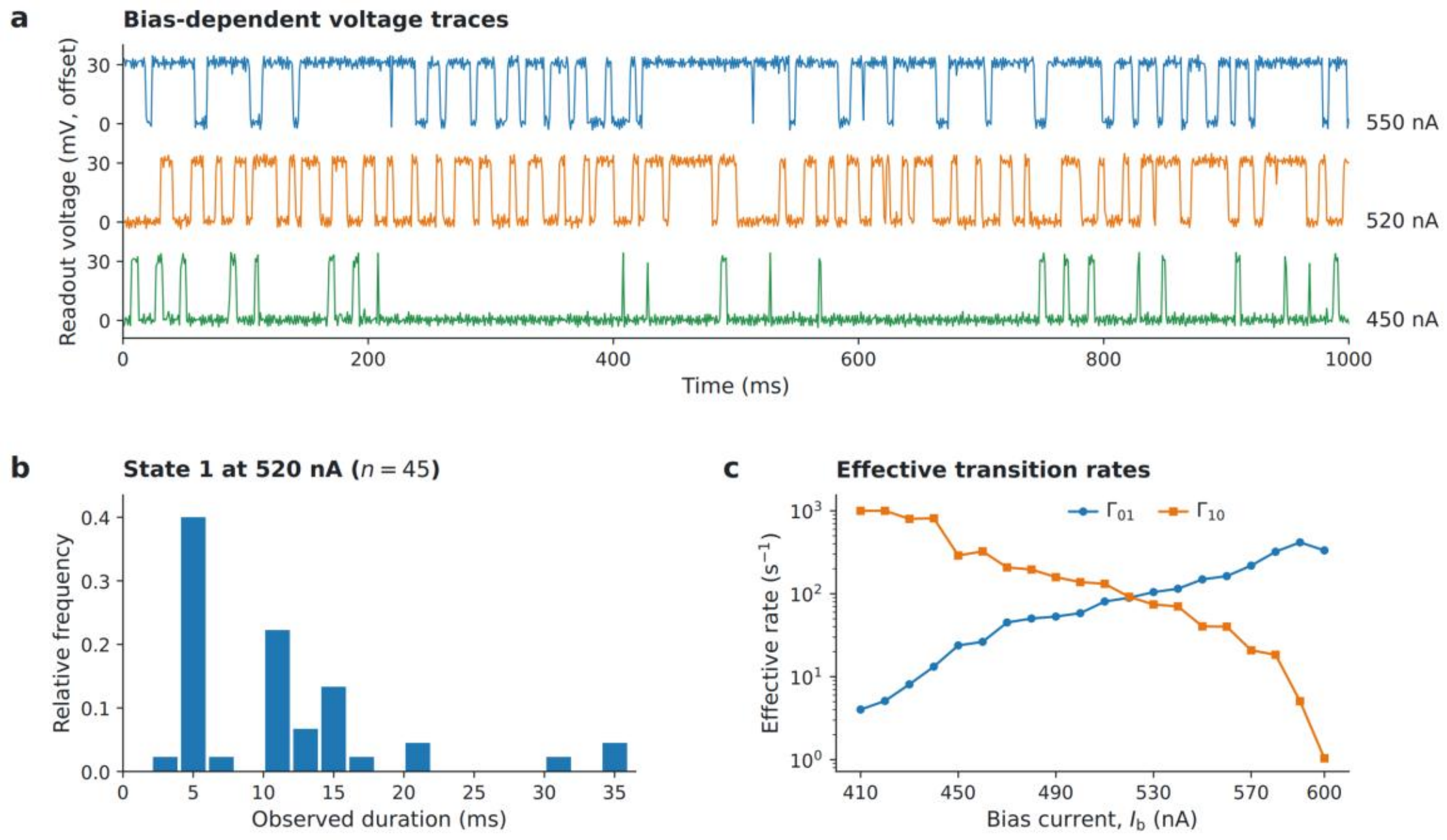

**Fig.** 2 | Stochastic dynamics of the Josephson junction p-bit. **a**, Voltage traces at bias currents of 450, 520 and 550 nA. Each trace spans 1 s at a sampling interval of 1 ms. **b**, Dwell time distribution for state 1 (the finite-voltage state) at 520 nA. The vertical axis gives the relative frequency of each dwell time among 45 intervals. **c**, Effective transition rates as a function of bias current. $\Gamma_{01}$ and $\Gamma_{10}$ denote the rates of transitions from 0 to 1 and from 1 to 0, respectively.

Conventional studies of Josephson junction switching often focus on individual escape events[24,39]. A p-bit requires repeated stochastic transitions between two states through escape and retrapping. The external bias must also control the relative stability of the states so that their occupation probabilities can be tuned continuously. However, direct observation of stochastic voltage time series alone makes it difficult to quantify the switching dynamics and reveal the mechanism of probability control. Therefore, in this section, we systematically analyse state transitions, dwell time distributions and effective transition rates in both directions at different bias currents. This analysis establishes a link between the stochastic switching dynamics and the macroscopic probability response.

To verify that the bias current can tune the stochastic dynamics of the Josephson junction, we continuously recorded the voltage across the junction at different fixed bias currents. The bias current ranged from 400 to 600 nA. At each bias current, we sampled the voltage at 1 ms intervals for 1 s, yielding 1,000 data points. Figure 2a shows the voltage traces at bias currents of 450, 520 and 550 nA. The measured readout voltage was mainly distributed around two levels of approximately 0 and 32 mV, corresponding to the zero-voltage and finite-voltage states of the Josephson junction, respectively. We selected the midpoint between the two voltage levels (16 mV) as the state discrimination threshold, and assigned the low and high voltage levels to states 0 and 1, respectively.

The junction switched repeatedly and randomly between the two voltage states (Fig. 2a). We converted each voltage trace into a binary sequence using the threshold. We then extracted the dwell times in each state and counted transitions in both directions. In the operating range where a two-state continuous-time Markov process approximates the dynamics[40,41], the transitions can be represented as

$$0 \underset{\Gamma_{10}}{\overset{\Gamma_{01}}{\rightleftharpoons}} 1. \tag{9}$$

Here, $\Gamma_{01}$ is the effective transition rate from state 0 to state 1, and $\Gamma_{10}$ is the rate of the reverse transition. Together, these rates determine the steady-state occupation probabilities and the characteristic timescale of the dynamics[40,42]. Physically, $\Gamma_{01}$ is mainly associated with the thermally activated escape of the phase particle, whereas $\Gamma_{10}$ is closely related to the retrapping of the phase particle[25,26].

Quantifying the switching dynamics is important for evaluating physical p-bits. Studying the forward escape process alone can reveal the stochastic switching behavior of a device, but provides limited insight into its ability to continuously generate random binary outputs. Moreover, devices with the same steady-state probability response may differ significantly in their transition rates and the characteristic timescales of stochastic state updates. Measuring transition rates therefore reveals temporal characteristics that cannot be captured by the steady-state probability response curve alone. These measurements provide an experimental basis for assessing the state update capability, sampling efficiency and suitability of physical p-bits for probabilistic computing.

To characterize the dynamics of stochastic switching between the two states of the Josephson junction, we first analyzed the dwell times in the finite-voltage state. The dwell time is defined as the time interval between entry into a state and the next exit from that state. Its distribution reflects the stability of the corresponding state and the characteristic timescale of stochastic transitions[42,43]. Figure 2b shows the dwell time distribution of the finite-voltage state extracted from the binary voltage time series at a bias current of 520 nA. The measured dwell times ranged from 3 to 35 ms, with a mean of approximately 10.80 ms. The wide variation in dwell times indicates that the duration of the finite-voltage state is highly stochastic, reflecting the random nature of phase particle retrapping.

By measuring the cumulative dwell times in both states and counting the corresponding transition events at different bias currents, we can further determine the effective transition rates in both directions. These rates establish a quantitative relationship between stochastic switching dynamics and state occupation probabilities, revealing how the bias current controls the output probability. In addition, the characteristic timescale derived from the dwell times helps assess the temporal correlations between successive samples. This provides an experimental basis for selecting an appropriate sampling interval and optimizing the observation window for probabilistic computing.

To further investigate how the bias current controls the stochastic switching dynamics of the Josephson junction, we extracted the effective transition rates in both directions from the voltage time series recorded at different bias currents. Let $N_{01}$ and $N_{10}$ denote the total numbers of transitions from state 0 to state 1 and from state 1 to state 0 between consecutive samples, respectively. The sampling interval was 1 ms. Let $T_0$ and $T_1$ denote the cumulative durations of the sampling intervals that begin in state 0 and state 1, respectively. Since the final sample has no subsequent observation interval, we excluded it when calculating the cumulative observation times. The effective transition rates in both directions are then given by

$$\Gamma_{01} = \frac{N_{01}}{T_0}, \quad \Gamma_{10} = \frac{N_{10}}{T_1}. \tag{10}$$

Figure 2c shows how the effective transition rates in both directions vary with the bias current.As the bias current increased, $\Gamma_{01}$ generally increased and $\Gamma_{10}$ generally decreased. The bias current thus affected both escape and retrapping. As the current rose from 450 to 590 nA, the ratio $\Gamma_{01}/\Gamma_{10}$ increased by approximately three orders of magnitude. The measured occupation probability of the finite-voltage state rose from 0.076 to 0.988. Near the midpoint of the response, at $I_b = 520$ nA, $\Gamma_{01}$ and $\Gamma_{10}$ were 89.46 and 91.86 $s^{-1}$, respectively. The two states were therefore sampled with nearly equal probabilities. These trends agree with the tilted periodic potential model. As the forward bias current increases, the tilt of the periodic potential increases and the barrier to forward escape of the phase particle decreases. This promotes thermally activated escape. Meanwhile, the overall decrease in the retrapping rate further enhances the relative stability of the finite-voltage state. Together, these two processes increase the occupation probability of the finite-voltage state as the bias current increases. These stochastic dynamics explain the physical mechanism that enables programmable probability control in the Josephson junction p-bit.

At a fixed bias current, the long-term occupation probability of a state is defined as the limiting value of the ratio of the cumulative dwell time in that state to the total observation time. For the Josephson junction p-bit, the long-term occupation probability of the finite-voltage state is the steady-state probability of outputting state 1. It is a key physical quantity that characterizes the probability response of the device. Based on the definitions of the effective transition rates in both directions, we can establish a quantitative relationship between the stochastic switching dynamics and the long-term occupation probabilities. The fraction of time spent in state 1 is given by (Supplementary Note S2.1)

$$P_1 = \frac{\Gamma_{01}}{\Gamma_{01}+\Gamma_{10}}. \tag{11}$$

The occupation probability of state 0 is $P_0 = 1 - P_1$. At 520 nA, Eq. (10) gives $\Gamma_{01} = 89.46\ s^{-1}$ and $\Gamma_{10} = 91.86\ s^{-1}$. Equation (11) then gives $P_1 \approx 0.4934$, close to the directly measured value of 0.4883. This long-time statistical relation allows us to describe the programmable probability response in terms of the measured switching dynamics.

## 2.3 Programmable probability response and sampling accuracy

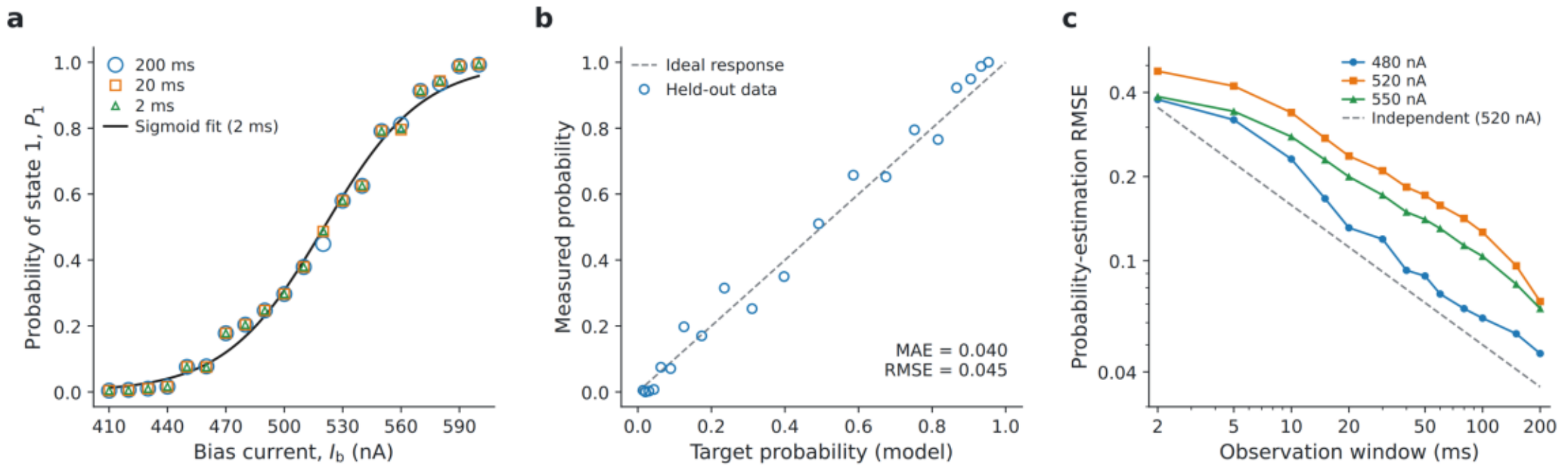

**Fig.** 3 | Probability control and sampling accuracy of the Josephson junction p-bit. **a**, Occupation probability of state 1 as a function of bias current for observation windows of 200, 20 and 2 ms. The data points represent the experimental measurements. The solid black line is a sigmoid fit to the 2 ms data. **b**, Comparison between the target probabilities calculated using the sigmoid model and the measured probabilities obtained from the held-out experimental data. **c**, Root mean square error (RMSE) of the probability estimates as a function of window length at 480, 520 and 550 nA. The dashed grey line shows the theoretical error for independent samples at 520 nA.

**Table 1 | Parameters of the sigmoid fits for three observation windows**

| Parameter | 200 ms | 20 ms | 2 ms |
| --- | --- | --- | --- |
| $I_{50}$ (nA) | 521.01 | 520.53 | 520.50 |
| $\alpha$ ($nA^{-1}$) | 0.03955 | 0.03940 | 0.03943 |
| $\Delta I_{10-90}$ (nA) | 111.12 | 111.55 | 111.44 |
| RMSE | 0.0307 | 0.0302 | 0.0301 |
| $R^2$ | 0.9927 | 0.9930 | 0.9930 |

To verify the programmable probability response of the Josephson junction p-bit, we further investigated how the bias current continuously tunes the state occupation probabilities. We also examined how the sampling window length affects the accuracy of probability estimation and calibration. In the experiment, we applied different bias currents to the device and continuously recorded its stochastic output voltage. We then converted the voltage time series into binary state sequences using the state discrimination rule described above. For a given bias current $I_b$, we estimated the output probability of the device as the fraction of N samples in state 1,

$$\hat{P}_1(I_b) = \frac{1}{N}\sum_{k=1}^{N} s_k. \tag{12}$$

where $s_k \in \{0, 1\}$ is the output state at sample $k$.

Figure 3a shows the probability response of the device for different sampling windows. We analyzed 20 sets of experimental data recorded at bias currents ranging from 410 to 600 nA. We used three sampling window lengths of 0.2, 0.02 and 0.002 s. For each bias current and window length, we calculated the fraction of time spent in state 1 within each window and averaged the results over all windows. We then compared these averages with the fitted sigmoid curve. The experimental results show that the occupation probability of state 1 follows a typical S-shaped curve as the bias current increases. It rises from 0.0040 at 410 nA to 0.9938 at 600 nA, covering almost the entire probability range of [0,1]. This result demonstrates that the device enables continuous probability control over a wide range.

To quantify the nonlinear relationship between the bias current and the output probability, we fitted the measured probability response using a sigmoid function. Based on Eq. (11), we define the logarithm of the ratio of the two transition rates as $g(I_b) = \ln \frac{\Gamma_{01}(I_b)}{\Gamma_{10}(I_b)}$. The steady-state occupation probability of state 1 can then be expressed as

$$P_1(I_b) = \frac{1}{1+\exp[-g(I_b)]}. \tag{13}$$

This equation gives the exact steady-state probability for the two-state Markov model. When the statistical relationship between the long-term occupation probability and the effective transition rates holds, the logistic form is an algebraic identity expressed in terms of the log rate ratio. The above equation can be further rewritten as (Supplementary Note S3.1)

$$P_1(I_b) = \frac{1}{1+\exp[-\alpha(I_b-I_{50})]}. \tag{14}$$

Here, $I_{50}$ is the bias current at which the occupation probability of state 1 equals 0.5. The steepness parameter $\alpha$ describes how sensitive the output probability is to changes in bias current, which determined by temperature and the stochastic dynamics parameters (Supplementary Note S3.2).

To assess how closely the device approximates an ideal probabilistic activation function, we fitted a sigmoid to the measurements for each observation window. We extracted four quantities. The midpoint $I_{50}$ identifies the operating point at which the two states are equally probable. The steepness parameter $\alpha$ measures the sensitivity of the output probability to bias current. The transition width $\Delta I_{10–90}$ is the change in current required to increase the probability from 0.1 to 0.9. It characterises the effective tuning range. The root mean square error (RMSE) measures the deviation of the observations from the fitted sigmoid.

Table 1 summarises the fits. For observation windows of 200, 20 and 2 ms, the fitted midpoints were 521.01, 520.53 and 520.50 nA, respectively. The corresponding values of $\alpha$ were 0.03955, 0.03940 and 0.03943 $nA^{-1}$, and the transition widths were 111.12, 111.55 and 111.44 nA. For all three windows, the RMSE was approximately 0.03 and the coefficient of determination ($R^2$) was approximately 0.993. The sigmoid therefore described the measured probability response well across all three window lengths.

In practical probabilistic computing, a device must provide a continuously tunable probability response[44]. It must also allow the output probability to be set to a specific value required by the algorithm. To achieve this, we inverted the experimentally calibrated sigmoid function to establish the inverse mapping from the target output probability $p$ to the bias current $I_b$,

$$I_b(p) = I_{50} + \frac{1}{\alpha} \ln\left(\frac{p}{1-p}\right), \quad 0 < p < 1. \tag{15}$$

Thus, this mapping allows us to calculate the bias current for a desired probability and sample a random state from the physical junction. We tested the calibration on held-out data (Fig. 3b). At each bias current, we used the interval from 0.1 to 0.5 s for calibration and the interval from 0.6 to 1.0 s for validation. The calibration yielded $I_{50}$ = 519.879 nA and $\alpha$ = 0.04105 $nA^{-1}$. We compared the nominal target probability at each preset current with the occupation fraction measured in the validation interval. Across the 20 bias points, the mean absolute error (MAE) was 0.0362, the RMSE was 0.0440 and the maximum absolute error was 0.0882. These results show that the calibrated mapping is reasonably accurate, and provide experimental support for programmable probability control in the Josephson junction p-bit.

In practical probabilistic computing, finite observation times introduce statistical fluctuations that affect the accuracy of output probability estimates[45,46]. To quantify this effect, we further investigated the relationship between the sampling window length and the probability estimation error. For each bias current, we defined the reference probability $P_{\text{ref}}$ as the mean occupation fraction of state 1 over the entire steady-state time series (all 1,000 samples recorded in 1 s). We then used a sliding window method to calculate the occupation fraction of state 1 for different window lengths. For each window length, the root mean square error (RMSE) of the probability estimates relative to $P_{\text{ref}}$ was calculated as

$$\text{RMSE}(T) = \sqrt{\frac{1}{M} \sum_{j=1}^{M} \left[\hat{P}_{1,j}(T) - P_{\text{ref}}\right]^2}, \tag{16}$$

where $T$ is the window duration, $M$ is the number of sliding windows and $\hat{P}_{1,j}(T)$ is the probability estimate in window $j$. We calculated $\hat{P}_{1,j}(T) = \frac{1}{N} \sum_{n=1}^{N} s_{j,n}$, where $N = \frac{T}{\Delta t}$ is the number of samples in each window and $\Delta t = 1 \text{ ms}$ is the sampling interval. The estimation error generally decreased with increasing window length at all bias currents (Fig. 3c). Near the midpoint of the probability response, increasing the window length from 2 to 200 ms reduced the RMSE from 0.4767 to 0.0714, which indicates that longer windows reduce the statistical error. In practical probabilistic computing, the sampling window length must be carefully selected to balance computational speed and the accuracy[18,19].

## 2.4 Computational experiments with the Josephson junction p-bit

To evaluate the applicability of the thermally activated Josephson junction p-bit to different computational tasks, we conducted experiments on three representative tasks, namely integer factorization, the numerical solution of the Poisson equation and reservoir computing. Given the limited number of physical devices available on our experimental platform, we used time-division multiplexing[5,19] to perform stochastic state updates for multiple logical p-bits with a single physical p-bit. The probabilistic network evolved through sequential updates of individual nodes.

In this architecture, an external controller stores the current state of each logical node. It calculates the target conditional probability of the node to be updated based on the network connections and the current node states. It then maps the target conditional probability to the corresponding bias current using the calibration established in Section 2.3. Under the timing control of the external controller, the physical p-bit samples each logical node in sequence. Each sampled state is immediately written back to the corresponding logical node and used to calculate the conditional probabilities of subsequent nodes[4,47]. By repeating this process, a single physical p-bit can drive the dynamic evolution of a probabilistic network with multiple nodes. This approach provides an experimental basis for evaluating the feasibility of using the Josephson junction p-bit for different computational tasks. Details of the operating principle and timing control are provided in the Methods section.

### 2.4.1 Integer factorization

Borders et al. demonstrated integer factorisation using a network of physical p-bits based on stochastic magnetic tunnel junctions[12]. They used many-body interactions to express factorisation as an energy minimisation problem. Their experiment showed how intrinsic device fluctuations could be used in combinatorial optimisation. For an integer $N$, the two unknown factors $X$ and $Y$ are written in binary. Each unknown bit is represented by a logical p-bit. The energy function is

$$E = (XY - N)^2. \tag{17}$$

This energy is non-negative. It reaches its global minimum of zero only when the candidate factors satisfy $XY = N$. Expanding the energy in terms of many-body interactions gives the local input $I_i = -\partial E/\partial m_i$ for each logical node. The probabilistic network updates each node stochastically based on its local input. As a result, low-energy states have higher sampling probabilities at steady state[9,47,48]. Through this stochastic evolution, the network searches for factor pairs that satisfy the product constraint.

We used $N = 35$ in our experiment. Both factors of an odd integer must be odd, so we fixed the least significant bit of each candidate factor to 1. Four logical p-bits represented the remaining bits of the two three-bit factors. We defined the network state as $s = [x_1, x_2, y_1, y_2]$, where $x_i, y_i \in \{0,1\}$. The candidate factors are

$$X = 1 + 2x_1 + 4x_2$$

$$Y = 1 + 2y_1 + 4y_2. \tag{18}$$

The p-bit network consists of four logical p-bits and has $2^4 = 16$ possible states. The states 0111 and 1101 correspond to the factor pairs (5, 7) and (7, 5), respectively. Both pairs satisfy the product constraint $XY = 35$. The corresponding states are therefore two degenerate ground states with zero energy. The remaining 14 states all have positive energies. Expanding the energy function in terms of the binary variables yields coupling terms of up to fourth order, as follows

$$\begin{matrix} E = -0.3x_1 - 0.7x_2 - 0.3y_1 - 0.7y_2 - x_2y_1 - 1.4x_2y_2 - 0.6x_1y_1 \\ -x_1y_2 + 0.3x_1y_1y_2 + x_2y_1y_2 + 0.3x_1x_2y_1 + x_1x_2y_2 + 0.7x_1x_2y_1y_2 \end{matrix}. \tag{19}$$

For each node, the local input is the negative partial derivative of $E$ with respect to its state variable,

$$I_{x1} = 0.3 + 0.6y_1 + y_2 - 0.3y_1y_2 - 0.3x_2y_1 - x_2y_2 - 0.7x_2y_1y_2 \tag{20a}$$

$$I_{x2} = 0.7 + y_1 + 1.4y_2 - y_1y_2 - 0.3x_1y_1 - x_1y_2 - 0.7x_1y_1y_2 \tag{20b}$$

$$I_{y1} = 0.3 + 0.6x_1 + x_2 - 0.3x_1y_2 - x_2y_2 - 0.3x_1x_2 - 0.7x_1x_2y_2 \tag{20c}$$

$$I_{y2} = 0.7 + x_1 + 1.4x_2 - 0.3x_1y_1 - x_2y_1 - x_1x_2 - 0.7x_1x_2y_1. \tag{20d}$$

To map the logical nodes of the probabilistic network to the physical p-bit, we use Eq. (21) to convert the local input $I_{\mathrm{i}}$ of node i into the bias current $I_{\mathrm{b,i}}$ of the Josephson junction.

$$I_{\mathrm{b,i}} = I_0 + k_{\mathrm{I}}I_{\mathrm{i}}. \tag{21}$$

Here, $I_{\mathrm{i}}$ is the dimensionless local input to node *i* and $I_{\mathrm{b,i}}$ is the corresponding bias current. This mapping allows the measured probability response of the junction to govern each stochastic update. We measured the output probability over a bias range of 400–600 nA. A hyperbolic tangent fit gave a response midpoint of $I_0 = 520.5$ nA and an input scaling coefficient of $k_{\mathrm{I}} = 50.57$ nA.

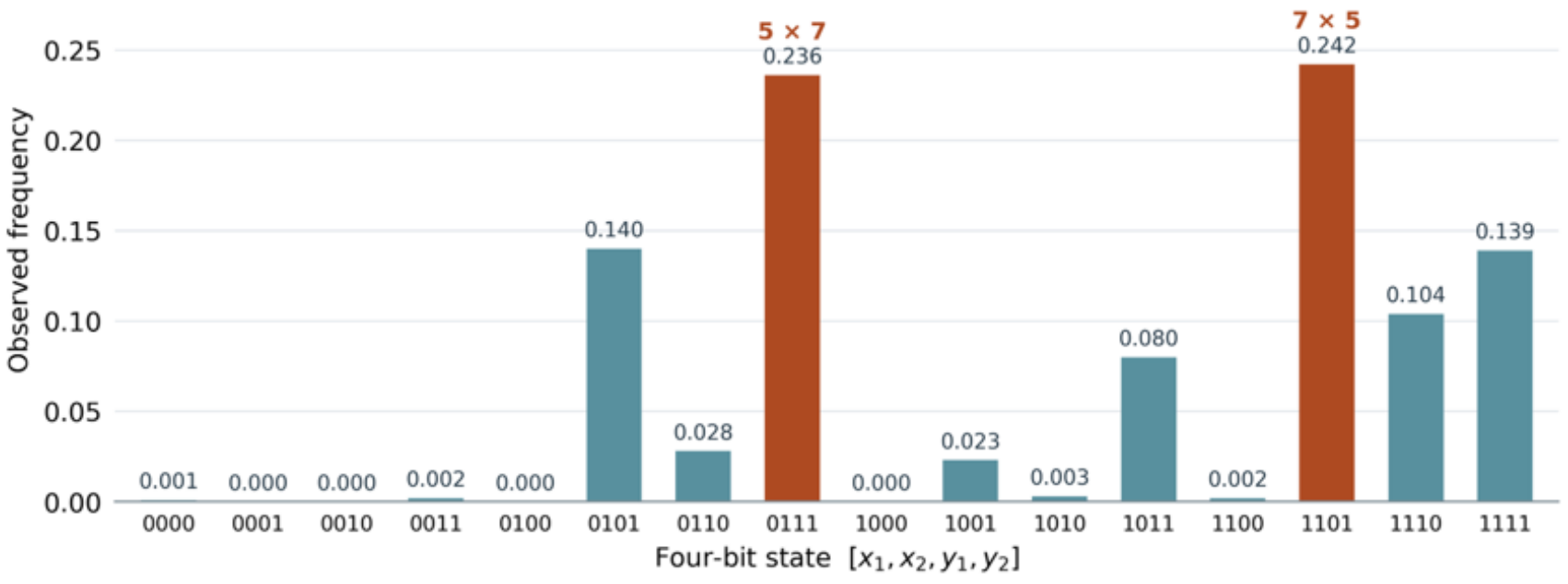

**Fig.** 4 | Experimental factorisation of 35. The bars show the observed frequencies of the four-bit states in 2,000 samples. The two orange bars mark the most frequent states, which represent 5 × 7 and 7 × 5.

At the start of the experiment, we initialized the four logical p-bits once and ran the probabilistic network for 2,000 sweeps. In each sweep, we updated the four logical nodes sequentially and then recorded the four-bit state vector of the network. We obtained 2,000 state samples and calculated the relative frequency of each state. As shown in Fig. 4, the two most frequent states were 0111 and 1101, with frequencies of 23.6% and 24.2%, respectively. According to the factor encoding scheme defined in Eq. (20), these two states correspond to the factor pairs (5, 7) and (7, 5), respectively. Both pairs satisfy the product constraint XY=35. The two degenerate ground states appear as distinct peaks in the probability distribution. Their similar sampling frequencies reflect the exchange symmetry of the two factors under the multiplication constraint. These results show that the energy function based on many-body interactions effectively guides the probabilistic network towards low-energy states. They also demonstrate the feasibility of using a Josephson junction p-bit for integer factorization.

### 2.4.2 Probabilistic solution of the Poisson equation

The Poisson equation is widely used in heat conduction, electromagnetic simulations and other fields[49,50]. In this work, we first study to propose a method for solving the Poisson equation using p-bits. The finite difference method is commonly used to convert the Poisson equation into a system of linear equations[51,52]. As an example, we consider the following one-dimensional Poisson equation with Dirichlet boundary conditions,

$$-\frac{d^2u(x)}{dx^2} = f(x), \quad x \in (0,1), \quad u(0) = u(1) = 0. \tag{22}$$

where $u(x)$ and $f(x)$ are continuous functions. Discretizing the Poisson equation using the finite difference method yields the following linear system,

$$A\boldsymbol{x} = \boldsymbol{b}. \tag{23}$$

The coefficient matrix is $\mathrm{A} = \begin{pmatrix} 2 & -1 & 0 & 0 \\ -1 & \ddots & \ddots & 0 \\ 0 & \ddots & \ddots & -1 \\ 0 & 0 & -1 & 2 \end{pmatrix} \in R^{n \times n}$. This matrix is real, Hermitian and positive semidefinite. We divide the interval $(0,1)$ into $n+1$ equal subintervals, leaving $n$ interior grid points. The solution vector $\boldsymbol{x} = (T_1, \cdots T_n)^t \in R^n$ has $n$ components. Sampling $f(x)$ at the interior grid points gives the $n$-dimensional vector $\boldsymbol{b}$. The superscript $t$ denotes transposition.

For these boundary conditions, $\mathrm{A}$ is symmetric and positive definite. The solution of the linear system is therefore the unique minimiser of the quadratic energy function[53]

$$E_h(\boldsymbol{x}) = \frac{1}{2}\boldsymbol{x}^T A\boldsymbol{x} - \boldsymbol{b}^T\boldsymbol{x}. \tag{24}$$

We consider a $4 \times 4$ matrix $\mathrm{A}$ with right-hand side $\boldsymbol{b} = (2, -2, 2, -1)^T$. We assume that each component of the solution $\boldsymbol{x} = (x_1, x_2, x_3, x_4)^{\boldsymbol{T}}$, $x_i$ can be represented by one bit. For each $x_i$, we set $p_{i0} = x_i$. Substituting the binary identity $p_i^2 = p_i$ into Eq. (24) gives

$$E_h = -p_1 + 3p_2 - p_3 + 2p_4 - p_1p_2 - p_2p_3 - p_3p_4. \tag{25}$$

We used the negative partial derivative of the energy with respect to each variable as its local input. The four inputs are

$$I_{10} = -\partial E_h/\partial p_1 = 1 + p_2. \tag{26a}$$

$$I_2 = -\partial E_h/\partial p_2 = -3 + p_1 + p_3. \tag{26b}$$

$$I_3 = -\partial E_h/\partial p_3 = 1 + p_2 + p_4. \tag{26c}$$

$$I_4 = -\partial E_h/\partial p_4 = -2 + p_3. \tag{26d}$$

We updated the nodes asynchronously in the order $p_1$, $p_2$, $p_3$ and $p_4$. After each update, the new state was immediately written back and used to calculate the inputs to subsequent nodes. We used Eq. (21) to convert the local inputs defined above into the corresponding bias currents for the Josephson junction.

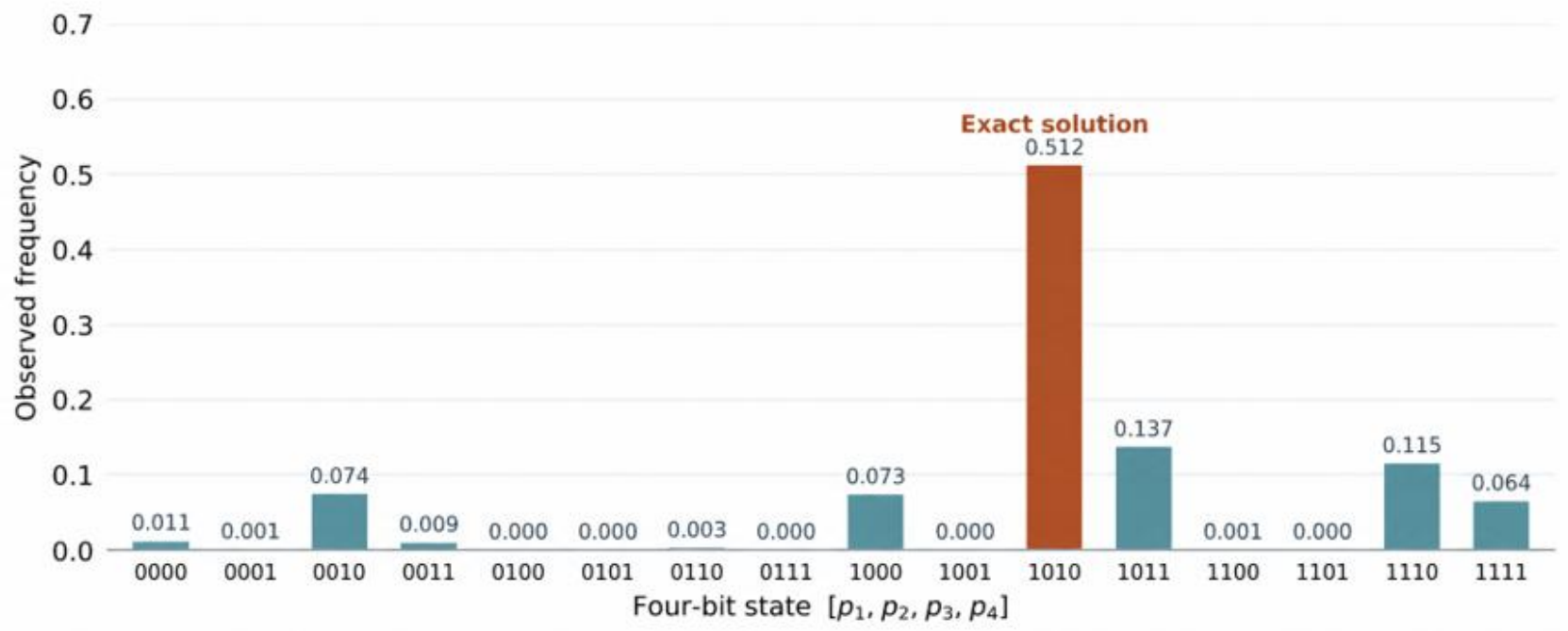

**Fig.** 5 | Experimental solution of the one-dimensional discrete Poisson equation. The bars show the measured frequencies of the four-bit states. The orange bar marks the exact solution, 1010.

We initialized the network state once and ran the network continuously for 5,000 sweeps. In each sweep, we updated the nodes sequentially in the order $[p_{10}, p_{20}, p_{30}, p_{40}]$ and recorded the network state after all four updates. The resulting experimental distribution is shown in Fig. 5. The observed frequency of state 1010 was 51.2%, approximately 3.74 times that of the second most frequent state, 1011 (13.7%). We decoded the most frequent state as $x = (1, 0, 1, 0)^{\mathrm{T}}$. Substituting this vector into the linear system gives $Ax = (2, -2, 2, -1)^{\mathrm{T}} = b$. Therefore, the most frequently sampled state corresponds to the exact solution with zero residual. The value of 51.2% represents the observed fraction of sweeps that yielded this solution. This result shows that, for small-scale linear systems whose exact solutions can be represented by binary variables, p-bit updates based on the negative energy gradient can concentrate the probability mass on the state of minimum potential energy.

### 2.4.3 Reservoir computing

A recurrent neural network (RNN) combines the current input $u(t)$ with a state $\boldsymbol{x}(t-1)$ that carries information about earlier inputs. In reservoir computing (RC)[54–56], the recurrent connections remain fixed. A linear readout predicts the target from features $\boldsymbol{r}(t)$ of the network response. For an RNN with a tanh activation, the two operations are

$$\mathbf{x}(t) = \tanh[\mathbf{W}_{\mathrm{res}}\mathbf{x}(t-1) + \mathbf{W}_{\mathrm{in}}u(t) + \mathbf{b}_{\mathrm{res}}], \tag{27a}$$

$$\hat{\mathrm{y}}(t) = b + \mathbf{w}^{\mathrm{T}}\mathbf{r}(t). \tag{27b}$$

Here, $\boldsymbol{W}_{\mathrm{res}}$ and $\boldsymbol{W}_{\mathrm{in}}$ are the recurrent and input weights, and $\boldsymbol{b}_{\mathrm{res}}$ is a bias. A physical reservoir uses the nonlinear response of a driven system to transform the input history into measurable features[57,58]. Only the readout weights $\boldsymbol{w}$ and intercept $b$ are fitted to the targets[59,60].

We time-multiplexed a single Josephson junction p-bit across 16 logical sites. The controller stored one spin $s_i \in \{-1, +1\}$ per site on a square lattice with periodic boundaries. Each site received feedback from its four nearest neighbours. To update a site, the controller calculated a bias current from the input and those four spins, applied it to the junction and converted the measured waveform into one bit. It then wrote the bit back to that site. The stored spins and this feedback rule together formed the reservoir.

The controller encoded $u(t)$ as a dimensionless field $h(t)$ shared by all sites and held it fixed for one sweep of the lattice. Each site was updated once. With a uniform ferromagnetic coupling $J$, the local input and target probability at site $i$ were

$$x_i = J \sum_{j \in \mathrm{nn}(i)} s_j^{\mathrm{latest}} + h(t), \tag{28a}$$

$$P(s_i^{\mathrm{new}} = +1 | x_i) = \frac{1}{1+\exp(-\kappa x_i)}. \tag{28b}$$

Here, $s_j^{\mathrm{latest}}$ denotes the most recent value of neighbour $j$. The dimensionless gain $\kappa$ sets the steepness of the sigmoid. We used $\kappa$=1.6. Equation (28b) gives $\mathrm{E}[s_i^{\mathrm{new}} | x_i] = \tanh(\kappa x_i/2)$. Thus, the conditional mean has the same nonlinear form as the activation in Eq. (27a). Each update used the individual measured bit.

In this experiment, we fitted the event probability to $P_{\mathrm{cal}}(1|I_b) = \sigma[\alpha(I_b - I_{50})]$, where $\sigma(z) = 1/(1 + e^{-z})$. For the prediction run, the fit gave $I_{50}$=396.0nA and $\alpha$=0.09268$\mathrm{nA}^{-1}$. Note that the probability response is shifted along the bias current axis compared with that in Fig. 3a. This shift is due to an adjustment of the refrigerator temperature before the experiment. The mapping from $x_i$ to $I_{b,i}$ is given by

$$I_{b,i} = I_{50} + \frac{\kappa}{\alpha} x_i. \tag{28c}$$

This mapping assumes that the device response follows the calibration. For reservoir computing, we used a bias current range of 300–500 nA. After each measurement, the controller wrote $s_i = 2b_i - 1$ to site $i$ and retained the other 15 spins, $b_i \in \{0,1\}$. A flip from −1 to +1 increased the contribution to each neighbour’s local input by $2J$.

We divided the lattice into two sublattices. A site was even if its row and column indices summed to an even number. The controller updated the eight even sites using the odd spins from step t−1, then updated the eight odd sites using the new even spins. These odd spins in turn drove the even sites at step t+1. The 16 calls in one sweep thus implemented the recurrence

$$\mathbf{S}^J(t) = F_J[\mathbf{S}^J(t-1), h(t), \boldsymbol{\xi}_t]. \tag{28d}$$

For each coupling $J$, the 16-spin configuration $\mathbf{S}^J(t)$ in Eq. (28d) plays the role of the internal state $\mathbf{x}(t)$ in Eq. (27a). The map $F_J$ describes one sweep and $\xi_t$ denotes the random outcomes of the device calls. By retaining the spins for the next sweep, the controller preserves information about past inputs even if successive p-bit samples at fixed bias are independent.

The controller also uses the stored spins to form the input to the external linear readout. In the prediction experiment, $\mathbf{S}(t)$ collects the states of three lattices with different couplings. A fixed rule $\Psi$ extracts 16 features from the states before and after each sweep and the applied field. Appending the current input $u(t)$ gives

$$\mathbf{r}_{16}(t) = \Psi[\mathbf{S}(t), \mathbf{S}(t-1), h(t)], \mathbf{r}_{17}(t) = \left[\mathbf{r}_{16}^{\mathrm{T}}(t), u(t)\right]^{\mathrm{T}}. \tag{28e}$$

Standardising $\mathbf{r}_{17}(t)$ gives the readout vector $\mathbf{r}(t)$ in Eq.(27b). Once these vectors have been collected, training consists solely of fitting the weights $\mathbf{w}$ and intercept $b$ of the external linear readout. This fit requires no further p-bit calls and leaves the couplings and update rule unchanged.

We chose the Mackey–Glass (MG) time series[61] because its evolution depends on both the present and a delayed value[62]. The continuous variable $u_c(\theta)$ obeys

$$\frac{du_c(\theta)}{d\theta} = \frac{\beta u_c(\theta-\tau)}{1+u_c(\theta-\tau)^n} - \gamma u_c(\theta). \tag{29}$$

We obtained $u(t)$ by Euler integration with a unit step, $\beta$=0.2, $\gamma$=0.1, $\tau$=17 and $n$=10. We mapped the range of values observed during washout and training linearly to [−1.5,1.5] and limited the field $h(t)$ to this interval. At each step, the same input drove three uncoupled lattices with $J$=0.4, 0.6 and 0.7. The controller stored 16 spins per lattice and made 48 calls to the same p-bit per input.

For each sublattice, we computed the mean spin, the fractions of spins that flipped in each direction and the mean product of each spin and its local field. The flip fractions compare the states before and after the sweep. We recalculated the local fields from the final configuration. These four quantities for each of the two sublattices gave eight features per lattice. To form $\mathbf{r}_{16}(t)$, we combined the eight features at $J = 0.7$ with the eight componentwise averages for $J = 0.4$ and $J = 0.6$.

We initialised the spins to −1 before a 10-step washout and retained the states throughout training and testing. We used the next 100 steps to standardise each feature and fit the linear readout by ridge regression, using $\mathbf{r}(t)$ to predict the next sample $u(t + 1)$. We then fixed the scaling parameters, weights and intercept. At each of 200 test steps, the observed $u(t)$ drove the reservoir and the readout predicted the next value.

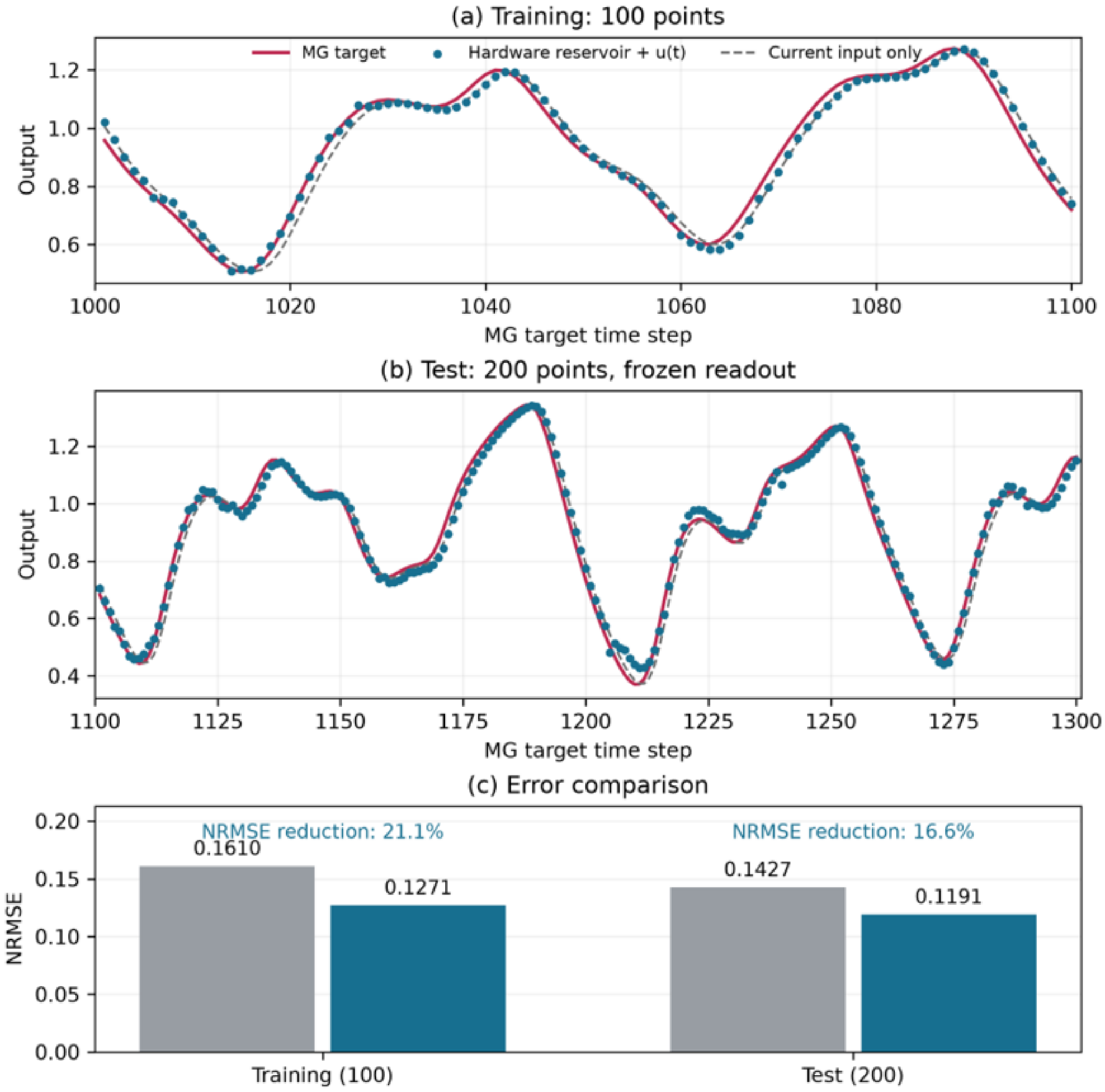

**Fig.** 6 | One-step prediction of the Mackey–Glass time series and normalised root mean square error (NRMSE). **a**, Training over 100 steps. **b**, Testing over 200 steps with fixed readout weights. The red line shows the target, blue dots show predictions from the hardware reservoir and $u(t)$, and the dashed grey line shows the baseline using only $u(t)$. **c**, Errors and relative reductions in error for the same run.

In this experimental run, adding the reservoir features to a linear readout of $u(t)$ reduced the test NRMSE from 0.1427 to 0.1191 (16.6%) over 200 points. The training NRMSE fell from 0.1610 to 0.1271 (21.1%, Fig. 6c).

## 3. Discussion

In this work, we proposed and demonstrated a p-bit based on an Al/AlOx/Al Josephson junction. The device uses stochastic phase dynamics driven by thermal fluctuations to generate random binary outputs. The bias current controls the output probability. We further demonstrated the applicability of the device to different probabilistic computing tasks.

The main contribution of this work is to convert the intrinsic stochastic dynamics of a Josephson junction driven by thermal fluctuations into a programmable probabilistic computing function. In conventional superconducting electronics, stochastic escape induced by thermal fluctuations is generally considered undesirable because it reduces switching predictability and circuit reliability[39,63]. In this work, we use this physical process as a source of randomness to construct a basic computing unit with a controllable probability response. The effective noise temperature of the device exceeds the crossover temperature. In this regime, thermal fluctuations can drive the phase particle across the bias-dependent potential barrier, causing the Josephson junction to switch from the zero-voltage state to the finite-voltage state. Adjusting the bias current changes both the escape barrier and the thermally activated escape rate of the phase particle[24,32]. Meanwhile, the ability of the device to operate continuously as a p-bit also depends on the retrapping dynamics of the phase particle. In the operating regime where stochastic transitions occur in both directions, the dynamic balance between escape and retrapping determines the steady-state probability response of the device.

The two-state probability model developed in this work shows that $P_1 = \Gamma_{01}/(\Gamma_{01} + \Gamma_{10})$. The sigmoidal probability response can be explained by the bias dependence of the transition rates. This model establishes a quantitative relationship between the microscopic stochastic switching dynamics and the macroscopic probability response. It provides a theoretical basis for understanding the probability control mechanism of the Josephson junction p-bit and guiding further device optimisation. Specifically, the relative magnitudes of the two transition rates determine the steady-state output probability, whereas their sum determines the characteristic relaxation time in the two-state Markov model[40,42]. This relationship also provides a clear direction for further device optimization. The potential barrier height and the transition rates in both directions can be tuned by adjusting key parameters, including the critical current, junction capacitance, effective damping and operating temperature. These adjustments could enable the joint optimization of the probability tuning range, control precision and effective sampling rate.

We demonstrated the applicability of the Josephson junction p-bit to three representative computational tasks, namely integer factorization, the numerical solution of the Poisson equation and reservoir computing. These tasks involve discrete state space search, numerical equation solving and data-driven information processing, respectively. They use different computational models, state encoding schemes and node update rules. By mapping the probability required for each state update to the corresponding bias current, we enabled a single physical p-bit to support multiple computational models. These results demonstrate the potential of the Josephson junction p-bit as a general-purpose physical sampling unit for probabilistic computing.

All computational experiments in this work were performed using a single physical Josephson junction. Through time-division multiplexing, the physical device sequentially performed stochastic sampling for multiple logical nodes in different time slots. This process enabled the state evolution of the probabilistic network. We have yet to implement a parallel probabilistic computing array consisting of multiple physical Josephson junctions. The parallel computing capability and scalability of the system therefore require further experimental investigation.

From the perspective of device integration, the fabrication processes for Al/AlOx/Al Josephson junctions are relatively mature[64,65,66]. These processes provide a technological basis for the high-density integration of probabilistic computing units on a chip. However, the development of large-scale probabilistic computing systems still faces challenges in device uniformity, bias control, signal readout and node interconnection. For example, variations in fabrication parameters, such as junction area and tunnel barrier thickness[67,68], may lead to device-to-device variations in critical current and junction capacitance[68,69]. These variations can further affect the midpoint and steepness of the probability response, as well as the stochastic transition rates. Therefore, it is necessary to systematically investigate how variations in device parameters affect the performance of probabilistic computing[70]. Individual bias calibration and parameter compensation should also be explored to improve the uniformity of probability responses across multiple devices[44].

In summary, we demonstrated the feasibility of constructing programmable p-bits using the intrinsic thermal fluctuations of Josephson junctions through studies of device physics, stochastic dynamics, probability control and computational applications. Our results show that a Josephson junction can generate random binary outputs with a continuously tunable probability and serve as the physical sampling unit for various probabilistic computing tasks. Future work will focus on device uniformity, on-chip bias and readout circuits, programmable coupling between nodes and parallel probabilistic computing arrays. We will further evaluate the potential of this approach in terms of integration density, sampling throughput, computational accuracy and system-level energy efficiency. These studies will provide a foundation for developing large-scale superconducting probabilistic computing systems.

# 4. Methods

## 4.1 Device fabrication

We fabricated the Josephson junction using a combination of laser direct-write lithography and double-angle electron-beam evaporation. The fabrication process consisted of two main stages, namely electrode fabrication and Josephson junction fabrication. Electrode fabrication. We used a (0001)-oriented sapphire wafer with a thickness of 430 μm as the substrate. We first cleaned the substrate with acetone and isopropanol in sequence and then baked it at 180 °C for 2 h to remove residual solvents and adsorbed moisture. We subsequently deposited a 100 nm thick aluminum film on the sapphire substrate at a deposition rate of 0.5 nm $s^{-1}$ under a vacuum pressure of $10^{-5}$ Pa. We patterned the underlying superconducting circuit by spin-coating RZJ-390PG photoresist, followed by laser direct-write exposure, development, wet etching and resist stripping.

To fabricate the junction, we spin-coated a layer of LOR10B followed by a layer of RZJ-390PG photoresist. The two layers dissolved at different rates during development after laser exposure. This produced a suspended Dolan bridge with an undercut that served as the shadow mask for double-angle evaporation[65,71]. Before deposition, we used argon ion ($Ar^+$) milling to remove native oxide and residual contaminants from the exposed aluminium. This step ensured good electrical contact between the junction electrodes and the underlying superconducting circuit[72]. We then formed the superconductor–insulator–superconductor tunnel junction by double-angle electron-beam evaporation. We deposited 100 nm of aluminium at +55° to form the lower electrode. We oxidised its surface in oxygen at 1 Pa for 30 min to form the $AlO_x$ tunnel barrier. We then deposited 120 nm of aluminium at −55° to form the upper electrode. The shadow cast by the Dolan bridge caused the electrodes to overlap in the designated area, forming an $Al/AlO_x/Al$ trilayer junction. Finally, we used acetone and N-methyl-2-pyrrolidone (NMP) for lift-off to remove the remaining resist and excess metal.

## 4.2 Time-division multiplexing of a single p-bit

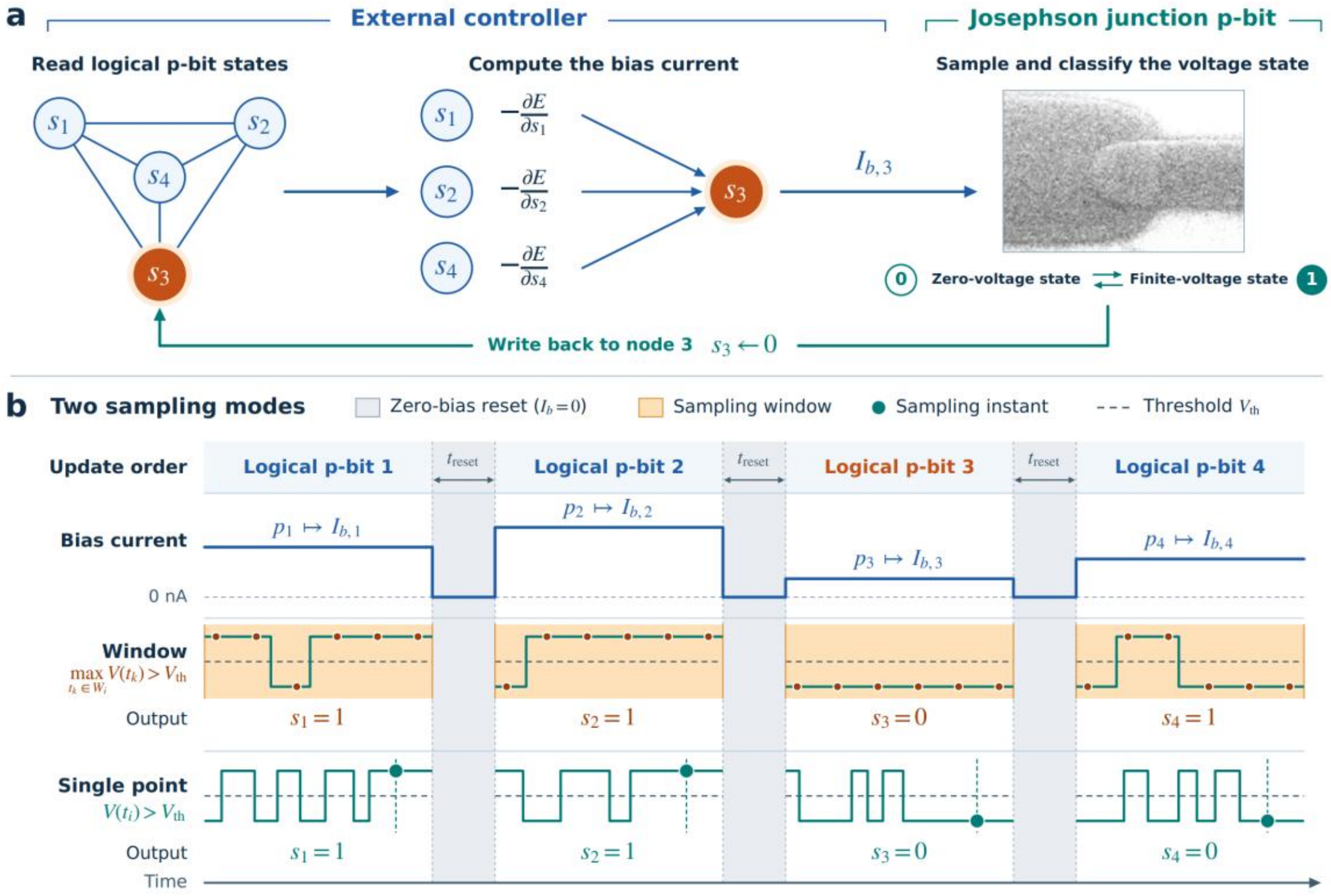

**Fig.** 7 | Time-division multiplexing of a Josephson junction p-bit. **a**, the solve model with four fully connected logical p-bits. The SEM image on the right shows the junction used in this work. The three input branches are labelled with the negative partial derivatives of the energy $E$ with respect to $s_1$, $s_2$ and $s_4$. In the third time slot, the controller applies the bias current $I_{b,3}$ to the junction and writes the sampled value 0 back to $s_3$. **b**, four logical p-bits share one physical device in sequence. The pale orange shading marks the third time slot shown in **a**. This work supports two sampling modes. In window sampling, the output is set to 1 if at least one sampled voltage within a predefined time window exceeds the threshold. In single-point sampling, the output is set to 1 if the voltage at a predefined sampling instant exceeds the threshold.

In this work, we used one physical Josephson junction p-bit as a stochastic sampling unit and employed time-division multiplexing to update multiple logical p-bits sequentially[5,19]. Figure 7 illustrates the operating principle. As shown in Fig. 7a, an external controller stored the current state of each logical node, calculated the bias current and controlled the sampling timing. During the time slot assigned to the $i$th logical node, the controller first read the latest state of the probabilistic network. It then calculated the corresponding bias current $I_{\mathrm{b,i}}$ based on the state update rule of the specific computational task and the calibrated probability response of the device. The controller applied this bias current to the Josephson junction and used the intrinsic stochastic dynamics of the device to perform probabilistic sampling. The binary sample $s_{\mathrm{i}}$ was obtained using the voltage discrimination rule described above. The sampled state was immediately written back to the $i$th logical node, while the states of all other nodes remained unchanged. The controller then used the updated network state to calculate the bias current for the next logical node.

Figure 7b shows the timing diagram of time-division multiplexing for four logical p-bits. We divided each network update cycle into four equal time slots and assigned each slot to one logical p-bit. During their respective time slots, the logical p-bits shared the same physical Josephson junction in sequence. Each time slot involved three operations, namely bias current setting, stochastic sampling and state write-back. A cooling interval of 20 ms ($t_{reset}$) was introduced between successive logical p-bit updates to reduce correlations between logical p-bits. The sampling interval was set to 150 ms, with the sampling instant set to 100 ms after the start of each interval. Further discussion of these correlations is provided in Supplementary Note S5.1. One network sweep was completed after all logical nodes had been updated in the predefined order. Repeating this process periodically enabled the sequential evolution of a multi-node probabilistic network using a single physical p-bit.

## Data and code availability

In this work, the raw sampling data of the output voltage under different bias conditions are publicly available at [https://gitee.com/xzphys/sampling-of-the-control-voltage-and-output-voltage-of-the-josephson-p-bit/tree/master/]

# Supplementary Information

## Supplementary Note 1. Thermal activation and stochastic phase dynamics of the Josephson junction

### S1.1 Stochastic RCSJ equation

The Josephson relations link the current and voltage to the phase difference[1]

$$I_s = I_c \sin\varphi. \tag{S1}$$

$$V = \frac{\Phi_0}{2\pi}\dot{\varphi}. \tag{S2}$$

In the resistively and capacitively shunted junction (RCSJ) model[2,3], current conservation with a thermal noise current give

$$I_b + I_n(t) = I_c \sin\varphi + \frac{V}{R} + C\frac{dV}{dt}. \tag{S3}$$

Substituting Eq. (S2) into Eq. (S3) gives

$$\frac{\Phi_0 C}{2\pi}\ddot{\varphi} + \frac{\Phi_0}{2\pi R}\dot{\varphi} + I_c \sin\varphi = I_b + I_n(t). \tag{S4}$$

At classical thermal equilibrium, we assume white noise with $\langle I_n(t) \rangle = 0$. Multiplying Eq. (S4) by $\Phi_0/(2\pi)$ gives

$$M\ddot{\varphi} + \eta\dot{\varphi} + \frac{dU}{d\varphi} = \xi(t). \tag{S7}$$

Here, $M = C\left(\frac{\Phi_0}{2\pi}\right)^2$, $\eta = \frac{1}{R}\left(\frac{\Phi_0}{2\pi}\right)^2$ and $\xi(t) = \frac{\Phi_0}{2\pi} I_n(t)$. This equation describes the stochastic motion of a phase particle with inertia and damping in an effective potential. Thermal noise drives the motion.

### S1.2 Tilted potential well and thermal activation barrier

We define the Josephson energy as

$$E_J = \frac{\Phi_0 I_c}{2\pi} \tag{S12}$$

and the normalized bias current as

$$i = \frac{I_b}{I_c}. \tag{S13}$$

The potential energy corresponding to Eq. (S7) is

$$U(\varphi) = -E_J(\cos\varphi + i\varphi). \tag{S14}$$

Differentiating the potential energy gives

$$\frac{dU}{d\varphi} = E_J(\sin\varphi - i). \tag{S15}$$

Setting this derivative to zero gives

$$\sin\varphi = i. \tag{S16}$$

For $0 < i < 1$, the potential minimum is at

$$\varphi_m = \arcsin i, \tag{S17}$$

and the maximum of the forward barrier is at

$$\varphi_b = \pi - \arcsin i. \tag{S18}$$

The barrier height is

$$\Delta U = U(\varphi_b) - U(\varphi_m). \tag{S19}$$

Substituting Eqs. (S17) and (S18) into Eq. (S19) gives

$$\Delta U = 2E_J\left[\sqrt{1 - i^2} - i\arccos i\right]. \tag{S20}$$

## S1.3 Plasma frequency and crossover temperature

Expanding the potential energy to second order about the minimum gives

$$U(\varphi_m + \delta\varphi) \approx U(\varphi_m) + \frac{1}{2}U''(\varphi_m)(\delta\varphi)^2. \tag{S24}$$

The curvature of the potential at the minimum is

$$U''(\varphi_m) = E_J\sqrt{1 - i^2}, \tag{S25}$$

and the plasma frequency of the phase particle is

$$\omega_p = \sqrt{\frac{U''(\varphi_m)}{M}}. \tag{S26}$$

Substituting the expressions for the curvature and mass gives

$$\omega_p(i) = \sqrt{\frac{2eI_c}{\hbar C}}(1 - i^2)^{1/4}. \tag{S27}$$

Defining the zero-bias plasma frequency as

$$\omega_{p0} = \sqrt{\frac{2eI_c}{\hbar C}}, \tag{S28}$$

we obtain

$$\omega_p(i) = \omega_{p0}(1 - i^2)^{1/4}. \tag{S29}$$

The quality factor is defined as

$$Q(i) = \omega_p(i)RC. \tag{S30}$$

For weak damping, the approximate crossover temperature is[4]

$$T_{\text{cross}} \approx \frac{\hbar\omega_p}{2\pi k_B}. \tag{S31}$$

For Ohmic damping, the corrected crossover temperature is given by[4]

$$T_{\text{cross}} = \frac{\hbar\omega_p}{2\pi k_B}\left[\sqrt{1 + \frac{1}{4Q^2}} - \frac{1}{2Q}\right]. \tag{S32}$$

Equation (S32) applies to this damping model. The environmental impedance of a Josephson junction may vary with frequency. Frequency-dependent damping requires a more complete model.

In this experiment, the effective temperature must satisfy

$$T_{\text{eff}} > T_{\text{cross}}(I_b), \tag{S33}$$

and must remain below the superconducting transition temperature.

# Supplementary Note 2. Two-state stochastic dynamics and dwell times

## S2.1 Two-state master equation and steady-state occupation probabilities

We approximate the measured output by a continuous-time two-state Markov process[5].

$$0 \underset{\Gamma_{10}}{\overset{\Gamma_{01}}{\rightleftharpoons}} 1. \tag{S43}$$

The state probabilities satisfy

$$\frac{dP_0}{dt} = -\Gamma_{01}P_0 + \Gamma_{10}P_1, \tag{S44}$$

$$\frac{dP_1}{dt} = \Gamma_{01}P_0 - \Gamma_{10}P_1. \tag{S45}$$

The normalization condition is

$$P_0 + P_1 = 1. \tag{S46}$$

Substituting this condition into Eq. (S45) gives

$$\frac{dP_1}{dt} = \Gamma_{01} - (\Gamma_{01} + \Gamma_{10})P_1. \tag{S47}$$

We define

$$\lambda = \Gamma_{01} + \Gamma_{10}. \tag{S48}$$

Equation (S47) then becomes

$$\frac{dP_1}{dt} + \lambda P_1 = \Gamma_{01}. \tag{S49}$$

Its analytical solution is

$$P_1(t) = P_1^* + [P_1(0) - P_1^*]e^{-\lambda t}, \tag{S50}$$

where

$$P_1^* = \frac{\Gamma_{01}}{\lambda} = \frac{\Gamma_{01}}{\Gamma_{01}+\Gamma_{10}}. \tag{S51}$$

The corresponding steady-state probability of state 0 is

$$P_0^* = \frac{\Gamma_{10}}{\Gamma_{01}+\Gamma_{10}}. \tag{S52}$$

Thus, the transition rates in both directions determine the steady-state occupation probabilities of the two states.

# Supplementary Note 3. Programmable probabilistic response and finite-time sampling

## S3.1 Derivation of the sigmoid response from two-state dynamics

From Eq. (S51), we obtain

$$P_1^* = \frac{1}{1+\Gamma_{10}/\Gamma_{01}}. \tag{S67}$$

We define the logarithm of the rate ratio as

$$g(I_b) = \ln\frac{\Gamma_{01}(I_b)}{\Gamma_{10}(I_b)}. \tag{S68}$$

It follows that

$$\frac{\Gamma_{10}}{\Gamma_{01}} = e^{-g(I_b)}. \tag{S69}$$

Substituting Eq. (S69) into Eq. (S67) gives

$$P_1^*(I_b) = \frac{1}{1+\exp[-g(I_b)]}. \tag{S70}$$

This expression follows directly from the two-state master equation and holds when both transition rates are positive. Let $I_{50}$ denote the bias current at which the two states are equally probable. Then

$$\Gamma_{01}(I_{50}) = \Gamma_{10}(I_{50}), \tag{S71}$$

so that $g(I_{50}) = 0$. Expanding the logarithm of the rate ratio about $I_{50}$ gives

$$g(I_b) = g(I_{50}) + g'(I_{50})(I_b - I_{50}) + O[(I_b - I_{50})^2]. \tag{S73}$$

Neglecting terms of second order and higher and defining $\alpha = g'(I_{50})$, we obtain

$$g(I_b) \approx \alpha(I_b - I_{50}). \tag{S75}$$

Substituting Eq. (S75) into Eq. (S70) gives

$$P_1^*(I_b) \approx \frac{1}{1+\exp[-\alpha(I_b-I_{50})]}. \tag{S76}$$

## S3.2 Relation between the sigmoid slope and the thermal activation barriers

We use the model of thermally activated escape and retrapping in a Josephson junction[6]. Where this model applies, we assume that both effective transition rates have the approximate Arrhenius forms

$$\Gamma_{01} = A_{01}\exp\left(-\frac{\Delta U_{01}}{k_B T}\right), \tag{S77}$$

$$\Gamma_{10} = A_{10}\exp\left(-\frac{\Delta U_{10}}{k_B T}\right). \tag{S78}$$

The barriers and factors for the two directions may have different physical origins. Substitution into Eq. (S68) gives

$$g(I_b) = \ln\frac{A_{01}}{A_{10}} - \frac{\Delta U_{01} - \Delta U_{10}}{k_B T}. \tag{S79}$$

Differentiating with respect to the bias current at fixed temperature and evaluating the derivative at $I_{50}$ gives

$$\alpha = \left.\frac{d}{dI_b}\ln\frac{A_{01}}{A_{10}}\right|_{I_{50}} - \left.\frac{1}{k_B T}\frac{d}{dI_b}(\Delta U_{01} - \Delta U_{10})\right|_{I_{50}}. \tag{S80}$$

The sigmoid slope thus depends on how the effective barriers and their factors vary with bias in both directions. If the factors vary only weakly with bias, then

$$\alpha \approx -\left.\frac{1}{k_B T}\frac{d}{dI_b}(\Delta U_{01} - \Delta U_{10})\right|_{I_{50}}. \tag{S81}$$

This result suggests that the temperature and the parameters governing the stochastic dynamics of the device can change the transition width of the probability response.

# Supplementary Note 4. A 4 × 4 reservoir using a single p-bit

## S4.1 Recurrent states, nonlinear response and mean-field approximation

A recurrent neural network (RNN) retains information about past inputs in its recurrent state. For example, with a tanh activation function, the state update is given by

$$x(t) = tanh[W_{res}x(t-1) + W_{in}u(t) + b_{res}] \tag{S112}$$

Here, $x(t)$ is the internal state vector, $W_{res}$ and $W_{in}$ are the recurrent and input weight matrices, respectively, and $b_{res}$ is the bias. In reservoir computing (RC), these internal parameters remain fixed. We denote the state or an observable function of the state by $r(t)$. Only the linear readout is trained[7]. It is given by

$$\hat{y}(t) = b + w^T r(t) \tag{S113}$$

The dependence on the previous state provides memory. The activation function forms nonlinear combinations of current and past inputs. The linear readout then fits the target using these features. A physical reservoir can use a driven dynamical system to perform a similar state transformation[8]. Its trajectory need not reproduce the deterministic trajectory of Eq. (S112) point by point.

We used the tunable probability response of a Josephson junction p-bit to provide nonlinearity. The stored lattice states and Ising couplings provided recurrent feedback. We encoded the input as an external field, updated the logical array, extracted state features and trained the linear readout.

We used the same Josephson junction p-bit to update 16 logical sites sequentially. These sites formed a 4 × 4 square lattice with nearest-neighbour coupling and periodic boundary conditions. The controller stored the binary state $s_i \in \{-1, +1\}$ of each site, calculated the coupling input and wrote the random bit from the device back to the corresponding site. All bonds had the same ferromagnetic coupling $J$. A dimensionless external field $h(t)$ in the algorithm supplied the same input to all sites. Each sweep updated the even sites first and then the odd sites, with one call to the physical p-bit per site. The odd sites used the even-site states updated in the same sweep.

To update site $i$, the controller uses the latest states of its four nearest neighbours to calculate the local input given by

$$x_i = J \sum_{j \in nn(i)} {s_j}^{latest} + h(t) \tag{S114}$$

We define the dimensionless parameter $\kappa$ as the logit gain of the target probability response. It controls the steepness of the sigmoid as a function of the local input. We fixed $\kappa = 1.6$ in this study. The target conditional probability at each site is

$$p_i = P({s_i}^{new} = +1|x_i) = \sigma(\kappa x_i) \tag{S115}$$

Here, ${s_j}^{latest}$ is the latest stored state of a neighbouring site at the time of sampling, and $\sigma(z) = \frac{1}{1+e^{-z}}$. We invert the calibration curve to obtain the control voltage. The device realizes the target probability in Eq. (S115) when its response matches the calibration and the voltage is within the allowed range. Each output bit depends on whether the measured voltage exceeds the threshold. The conditional mean of the spin therefore satisfies

$$E[{s_i}^{new}|x_i] = 2p_i - 1 = tanh(\frac{\kappa}{2}x_i) \tag{S116}$$

Equation (S116) shows that a p-bit has only two outputs, ±1, yet its conditional mean has the same nonlinear form as the response of a tanh neuron. This relation explains how a stochastic binary network can implement the state transformation in RC. In the experiment, we retained each sampled spin value without replacing it by its mean. For each coupling $J$, we write the 16 updates in one sweep as

$$S^J(t) = F_J[S^J(t-1), h(t), \xi_t] \tag{S117}$$

Here, $S^J(t)$ is the state of the 16 logical spins, and $\xi_t$ denotes the physical random outputs in that sweep. The controller stores the previous states and feeds them back into subsequent local inputs. Past inputs can therefore continue to affect the current state. This memory arises from state retention, coupling feedback and updates over a finite time. The hysteresis and fading memory experiments probe path dependence and the decay of the response to past inputs, respectively. We next distinguish the conditional mean from the mean-field approximation for the entire network.

Equation (S116) is an identity for the conditional mean at a given local input. To describe the evolution of the mean state of the stochastic network, let $n$ count the individual site updates within one input step and let ${\mu_i}^{(n)} = E[{s_i}^{(n)}]$. When site $i$ is selected for update at step $n$ and $h(t)$ is held fixed, the ideal probabilistic model gives

$${\mu_i}^{(n+1)} = E\{tanh[\frac{\kappa}{2}(J\sum_{j \in nn(i)} {s_j}^{(n)} + h(t))]\} \tag{S118a}$$

Replacing the random field from the neighbouring sites by its mean gives a mean-field approximation similar to the update rule of a deterministic tanh network

$${\mu_i}^{(n+1)} \approx tanh[\frac{\kappa}{2}(J\sum_{j \in nn(i)} {\mu_j}^{(n)} + h(t))] \tag{S118b}$$

The states and mean values of the other sites remain unchanged. Equation (S118b) neglects local field fluctuations and correlations. It generally requires the fluctuations to be small on the scale of the nonlinear response. In general, taking the expectation and applying tanh do not commute. We do not assume that this approximation is exact for the 4 × 4 stochastic array. It only illustrates the connection to the nonlinear recurrent structure of an RNN. We used the individual measured bits throughout the experiment and did not generate training features from the mean-field dynamics.

Memory for time-series tasks requires both retention and forgetting. Past inputs should still affect the observable state after several updates, but the effects of distant inputs and arbitrary initial conditions should gradually decay. For a stochastic reservoir, this property concerns state distributions or statistics of observables measured over repeated runs. Two trajectories subject to independent noise need not converge point by point. We varied the input at step 3 and applied identical inputs thereafter to probe how the magnetization depended on input history. We evaluated the gain in prediction accuracy on a separate test interval. A nonzero hysteresis loop area or a long relaxation time alone does not guarantee that the readout can recover useful information about past inputs.

## S4.2 Device sampling, probability calibration and site updates

The Python control program called the MATLAB Engine, communicated with the signal generator through NI-VISA and read the voltage from the data acquisition card. We opened one VISA connection per experiment. The controller then wrote $s = 2b - 1$ back to the logical site. Together, the 375 voltage samples produced one site update. They did not count as 375 independent p-bit outputs.

Let $V_1, \ldots, V_{375}$ denote the 375 voltage samples from one device call. We define the output bit and the logical spin as

$$b = 1[max_{1 \le \ell \le 375} V_\ell > 0.185\ V],\ \ s = 2b - 1 \tag{S119}$$

This readout detects whether any sample exceeds the threshold within a finite window. Its empirical probability must be calibrated with the same output switching, waiting and acquisition protocol. Neither the instantaneous occupation probability nor the probability of the final state in the window can be substituted directly for this event probability. We fitted the following function to the calibration counts.

$$P_{cal}(1|I_b) = \sigma[\alpha(I_b - I_{50})],\ \ \sigma(z) = \frac{1}{1+e^{-z}} \tag{S120}$$

At the start of each batch of experiments, we set 21 bias currents from 300 to 500 nA in steps of 10 nA. We took 100 measurements per current, for a total of 2,100 device calls. In each round, we sampled each current once. We alternated between ascending and descending current order in successive rounds. For both calibration and site updates, we switched the output on and off for each waveform. We fitted an empirical sigmoid to the counts of output 1 using a binomial likelihood. The fit yielded the centre $I_{50}$ and the slope parameter $\alpha$ ($nA^{-1}$). We inverted the fitted relation to obtain the bias current for a target probability and then clipped the current to the allowed range. We used the initial calibration throughout each batch without refitting at each step.

For the local input $x_i$ in Eq. (S114), the target conditional probability is $\sigma(\kappa x_i)$. We equate the calibrated probability to the target probability, invert the relation in logit space and apply the bias current limits to obtain

$$I_{b,i} = clip[I_{50} + \frac{\kappa}{\alpha}(Jq_i + h), 300\ nA, 500\ nA] \tag{S121}$$

Here, $q_i$ is the sum of the four neighbouring spins and takes values of −4, −2, 0, 2 or 4. Equation (S121) reproduces the target sigmoid exactly only when the device response matches the calibration and no clipping occurs. We used a bias current range of 300–500 nA. The nominal conversion from source voltage to bias current was 10 nA per mV. The logical field $h$ and coupling $J$ are dimensionless. As in the original numerical model, we used the product of the sigmoid slope of 4 and the local field input gain of 0.4, giving $\kappa = 4 \times 0.4 = 1.6$. The target logit gain $\kappa$ differs from the device calibration slope $\alpha$ ($nA^{-1}$). The bias current gain is $\frac{\kappa}{\alpha}$ (nA). For the Mackey–Glass prediction run, the fitted midpoint was 396.0 nA and the gain was 17.26 nA per unit of local input. No bias current was clipped in this run. Under the standard convention for the Ising conditional distribution, $\kappa$ corresponds to $2\beta$. We did not use this correspondence to infer the physical temperature of the device.

The 4 × 4 square lattice has periodic boundary conditions. Each site has four nearest neighbours, one each above, below, to the left and to the right. All bonds have the same coupling $J$, with no regions of stronger or weaker bonds. The parity of the sum of the row and column indices defines two checkerboard sublattices of eight sites each. Each sweep updates all even sites and then all odd sites, in row-major order within each sublattice. Before each site update, the controller reads the current neighbour states and calculates $Jq + h$. Each input step holds $h$ fixed for exactly one sweep. In the Mackey–Glass (MG) experiment, the controller stored 16 states for each of three values of $J$. This gave 48 logical state variables with one physical source of randomness. The dimensions 16 and 17 refer to the number of readout features, which differs from the number of logical sites. We initialized all sites to −1 at the start of each experiment. In the MG experiment, we retained the configuration across washout, training and testing.

The map $F_J$ consists of 16 sequential local updates, and $\xi_t$ represents the random outputs measured from the device in that sweep. The controller overwrites only the site being updated and retains all other states. The stored logical configuration can therefore provide temporal memory even if the physical samples at a given bias are ideally independent. We added no input delay line or artificial decay coefficient. A hysteresis loop measured at a finite update rate indicates path dependence. Its area alone neither measures the memory capacity accessible to the readout nor guarantees prediction accuracy.

## S4.3 Observables and the combined 16-dimensional feature vector

At each input step, we updated three logical configurations with $J = 0.4$, 0.6 and 0.7. The branches were uncoupled and required a total of 48 calls to the physical p-bit. We express feature extraction as

$$r(t) = \Psi[S(t), S(t-1), h(t)] \tag{S122}$$

Here, $S(t)$ contains the stored logical configurations of all three branches. The fixed feature extraction rule $\Psi$ uses the magnetization and local stability after the sweep. It also compares the states before and after the sweep to compute the spin-flip fractions. Equation (S122) therefore includes $S(t-1)$ explicitly. Feature extraction requires no gradient-based training or additional device calls.

Let $A \in \{E, O\}$ denote the even or odd sublattice, each with eight sites. The states $s_i(t-1)$ and $s_i(t)$ refer to the start of the sweep and the end of all 16 updates, respectively. For each $J$, we define the magnetization and the fractions of spins that flip in each direction as

$$M_A(t) = \frac{1}{8}\sum_{i \in A} s_i(t) \tag{S123}$$

$${F_A}^+(t) = \frac{1}{8}\sum_{i \in A} 1[s_i(t-1) = -1, s_i(t) = +1] \tag{S124a}$$

$$F_A{}^{-}(t) = \frac{1}{8}\sum_{i \in A} 1[s_i(t-1) = +1, s_i(t) = -1] \tag{S124b}$$

Each denominator counts all eight sites in the sublattice, regardless of how many could flip in the specified direction during that sweep. To calculate local stability, we recompute the sum of the neighbouring spins after the full sweep. The local stability is then given by

$$\Lambda_A(t) = \frac{1}{8}\sum_{i \in A} s_i(t)[J q_i{}^{after}(t) + h(t)] \tag{S125}$$

The quantity $\Lambda_A$ measures the mean alignment of spins with their local fields. It is not an independently measured stability index. It contains a contribution from correlations between neighbouring spins and a term $h(t)M_A(t)$. The neighbour sum uses the four neighbouring states after the full sweep. This sum can differ from the instantaneous sum used for each sequential site update. The resulting vector of eight features is

$$f_J = [M_E, M_O, F_E{}^{+}, F_E{}^{-}, F_O{}^{+}, F_O{}^{-}, \Lambda_E, \Lambda_O]^T \tag{S126}$$

We retain the eight features for $J = 0.7$ and average the corresponding features for $J = 0.4$ and 0.6 to form a 16-dimensional readout vector

$$r_{16}(t) = [f_{0.7}{}^{T}(t), \frac{f_{0.4}{}^{T}(t) + f_{0.6}{}^{T}(t)}{2}]^T \tag{S127}$$

Equation (S127) combines the eight features for $J = 0.7$ with the eight element-wise averages for $J = 0.4$ and 0.6. The final vector is $r_{17} = [r_{16}{}^{T}, u(t)]^T$. The averages combine branches with different couplings under the same input. They do not represent averages over repeated experiments. Magnetization describes the macroscopic response, the flip fractions capture state changes during a sweep, and local stability includes neighbour correlations and the product of the field and the spin state. We calculate these quantities from stored states and known control parameters without additional device samples. The number of physical sampling devices, the number of logical states and the dimension of the linear readout should therefore be reported separately. We used one device, 48 binary state variables and 17 features.

The flip fractions compare states before and after a sweep, and local stability explicitly includes the current external field. The 16 features thus differ from direct readings of 16 spins. We did not append $u(t-1)$ as a separate feature.

## S4.4 Hysteresis and fading memory

We measured the response of the array using the global magnetization

$$M_J(t) = \frac{1}{16}\sum_{i=1}^{16} s_i{}^{J}(t) \tag{S128}$$

For each $J$, we first ran 30 sweeps at $h = -3$ to prepare the array for the hysteresis measurement. We then increased the field from −3 to 2.88 over 50 equally spaced values and decreased it from +3 to −3 over another 50 equally spaced values. We sampled the turning point once and used it for both branches of the plot. At each field value, we recorded $M$ after updating all 16 sites.

Preparation and one loop required $16 \times (30 + 100) = 2{,}080$ device calls per $J$. We calculated the loop area as the absolute value of the trapezoidal integral along successive data points. The measurements at $J = 0.4$, 0.7 and 0.8 shared one calibration. We measured $J = 0.6$ separately. Supplementary Fig. S3 shows the three couplings used in the MG experiment.

As shown in Supplementary Fig. S3a–c, the measured trajectories at $J = 0.4$, 0.6 and 0.7 all completed a cycle from $M = -1$ to $+1$ and back to $-1$. The ascending and descending branches were separated. Integration of the discrete trajectories gave loop areas of 1.539, 4.226 and 2.408, respectively. The measurement at $J = 0.6$ came from a separately calibrated batch. These single-cycle areas therefore describe the individual trajectories and do not establish a monotonic dependence on $J$. The hysteresis here reflects the dynamics of the logical spin network at a finite update rate. It is distinct from the current–voltage hysteresis of the device itself.

In the fading memory measurements, each trajectory started with all logical spins set to $-1$, without physical preparation or washout. We set $h(1) = 0.4$ and $h(2) = 0.2$. At step 3, we applied a pulse of $-0.6$, $-0.2$, 0.2, 0.6, 1.0 or 1.4. At steps 4–13, we applied ten equally spaced values from $-0.1$ to $-1.6$, followed by $-1.375$ and $-1.15$ at steps 14 and 15, respectively. All groups received the same inputs after the pulse. We recorded 30 complete trajectories for each coupling and pulse amplitude, giving $3 \times 6 \times 30 = 540$ trajectories. Each original record contained 25 steps. Supplementary Fig. S3 and the comparison of responses to past inputs use only the first 15 steps, without resampling or smoothing. The full acquisition required 216,000 site updates and an additional 2,100 device calls for initial calibration. The first 15 steps shown account for 129,600 site updates. We ordered the measurements by repeat number, then by $J$ and then by pulse amplitude. We reversed the pulse order on successive repeats. We calculated the means and shaded bands from the magnetization of the recorded trajectories. We did not average the raw voltages before assigning bits. This protocol probes the response to different input histories under a common subsequent drive. It does not measure free relaxation at a constant external field.

Supplementary Fig. S3d–f shows the mean magnetization and $\pm 1$ standard error for the first 15 steps. At step 4, when the inputs were again identical, the differences in mean magnetization between the largest and smallest pulses were 0.696, 0.604 and 0.279 for $J = 0.4$, 0.6 and 0.7, respectively. By step 15, the differences had fallen to $-0.088$, 0 and $-0.025$, respectively. All three were close to zero within statistical uncertainty. The decreasing separation between responses to different input histories indicates fading memory under this driving protocol. The initial separation was smaller at $J = 0.7$. This measurement characterizes observable short-term dependence on past inputs. The convergence of the magnetization curves does not imply that all microscopic information about the input history has been lost.

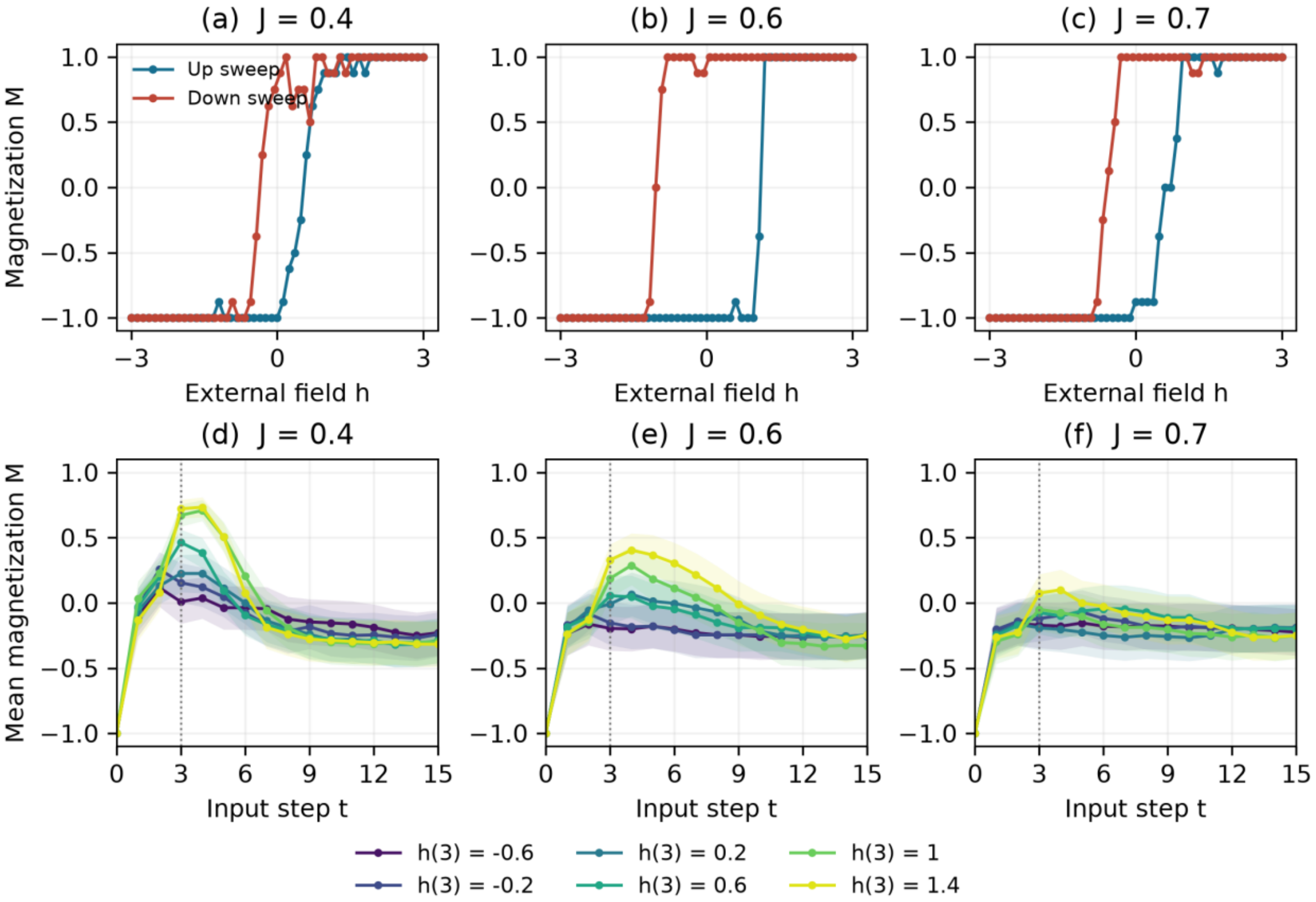

**Supplementary Fig. S3. Hysteresis and responses to past inputs in a 4 × 4 lattice updated by a single time-multiplexed p-bit.** **a–c,** Measured single-cycle $M$–$h$ loops for $J = 0.4$, 0.6 and 0.7. Each field value corresponds to one full sweep. The ascending and descending branches share one turning point. The data for $J = 0.6$ came from a separately calibrated batch. **d–f,** Responses to pulses at the same three couplings in a new set of measurements with 30 repeats. Only the first 15 of the 25 recorded steps are shown. All trajectories started from the same state. Only the input at step 3 differed, and all subsequent inputs were identical. Colours indicate $h(3)$. The vertical dashed lines mark the pulse time. Points and connecting lines show the mean over 30 trajectories. Shading indicates ±1 standard error. Each step on the horizontal axis corresponds to 16 calls to the physical p-bit. The shaded bands do not represent 95% confidence intervals and include no correction for systematic drift.

## S4.5 MG benchmark, input encoding, readout training and prediction results

To test whether the nonlinear response to past inputs could support time-series prediction, we generated benchmark data using the Mackey–Glass (MG) system. The MG system is a first-order dynamical model with nonlinear delayed feedback. It was originally developed to study oscillations and chaos in physiological control systems[9]. We used the univariate time series generated by this model as a prediction benchmark. With $\theta$ denoting continuous time, the dimensionless equation is

$$\frac{du_c(\theta)}{d\theta} = \frac{\beta u_c(\theta-\tau)}{1+u_c(\theta-\tau)^n} - \gamma u_c(\theta) \tag{S129}$$

Here, $u_c(\theta)$ is the continuous state, $\tau$ is the feedback delay, $\beta$ controls the strength of the delayed feedback, $\gamma$ is the linear decay coefficient and $n$ is the nonlinear exponent. We used $\beta = 0.2, \gamma = 0.1, \tau = 17, n = 10$ and applied the Euler method with a step size of $\Delta\theta = 1$. We denote the discrete samples by $u(t)$, where $t$ is an integer time step. The resulting update rule is

$$u(t+1) = u(t) + \frac{0.2u(t-17)}{1+u(t-17)^{10}} - 0.1u(t) \tag{S130}$$

Equation (S129) gives the continuous MG model. We generated the experimental input sequence one point at a time using Eq. (S130) with $\tau = 17, \beta = 0.2, \gamma = 0.1, n = 10, \Delta\theta = 1$. We set the first 18 values to $1.2 + 0.2(U - 0.5)$, where NumPy’s default_rng generated $U$ with seed 4411. We discarded the first 1,000 points of the generated sequence to obtain the benchmark series. We used software-generated random numbers only to prepare this common input. All random bits for the reservoir sites came from measured voltages. We indexed the retained series from zero. Samples 990–999 served as washout inputs. Training inputs 1000–1099 corresponded to targets 1001–1100, and test inputs 1100–1299 corresponded to targets 1101–1300. We updated all three coupling branches at each input step.

The next value of this series depends on both the current value and the delayed state. This dependence allows us to test whether the reservoir provides predictive information beyond the current value. For each sample, we drove the reservoir with the true current value $u(t)$ and used $u(t+1)$ as the continuous prediction target. We fitted the readout on the training interval alone and kept it fixed during testing. Using the range determined during training, we encoded the input as a uniform external field given by

$$h(t) = -1.5 + 3clip[\frac{u(t)-u_{min}}{u_{max}-u_{min}}, 0,1] \tag{S131}$$

We determined $u_{\text{min}}$ and $u_{\text{max}}$ from the known sequence during washout and training only. We held the field constant for one full lattice sweep. In the MG experiment, the input drove the state updates in Eq. (S117) continuously. We did not trace a full hysteresis loop at each input step.

The input scaling range included the final training target and gave $u_{\text{min}} = 0.5057730$ and $u_{\text{max}} = 1.2741898$. We mapped $u(t)$ linearly to $h \in [-1.5, 1.5]$. For inputs outside the training range, we clipped only the external field. The current input $u(t)$ appended to the readout retained its original value. We calculated the means and standard deviations of the 17 features using only the 100 training samples.

Let $r_j(t)$ denote the $j$th component of the 17-dimensional feature vector. We estimated $\mu_j$ and $\sigma_j$ from the training samples alone and set the scaling factor to 1 for any feature with zero variance. We used the same training range to normalize the target. The standardized features and normalized target are

$$\tilde{z}_j(t) = \frac{r_j(t)-\mu_j}{\sigma_j}, \quad y(t) = \frac{u(t+1)-u_{min}}{u_{max}-u_{min}} \tag{S132}$$

At each input step, we formed the 16 reservoir features in Eq. (S127) and appended the current raw input to obtain the 17-dimensional column vector $r_{17}(t)$. The readout based on the standardized features is

$$\hat{y}(t) = b + w^T \tilde{z}(t) = b + \sum_{j=1}^{17} w_j \tilde{z}_j(t) \tag{S133}$$

All training targets fell within this range, so scaling preserved their order. We estimated the output weights by solving the following least-squares problem with an $L_2$ penalty (ridge regression)[10]. We used the sum of squared errors without dividing by the sample count.

$$min_{w,b} \sum_{t \in train} [y(t) - b - w^T \tilde{z}(t)]^2 + \lambda \|w\|^2 \tag{S134}$$

During training, we stacked the row vectors $\tilde{z}(t)^T$ to form a $100 \times 17$ design matrix and used the true next-step values to form the target column vector. Ridge regression in Eq. (S134) yielded 17 weights and one unpenalized intercept. We trained only $w$ and $b$. The coupling $J$, update order, input encoding and feature definitions remained fixed. Although the readout is linear, the overall input–output mapping can be nonlinear because the state transformation is nonlinear and depends on input history.

We used $\lambda = 0.3$ for the reservoir. The baseline used only the current input $u(t)$ and had the same training targets, standardization procedure and intercept treatment, with $\lambda = 10^{-4}$. We left the intercept unpenalized and kept $J$ and the local update rule fixed during readout optimization. We converted the predictions back to MG units using the inverse linear transformation

$$\hat{u}(t+1) = u_{min} + (u_{max} - u_{min})[b + w^T \tilde{z}(t)] \tag{S135}$$

We initialized the logical sites and ran 10 washout steps to allow the influence of the initial configuration to decay. We then supplied 100 training samples in sequence, collected the features and fitted the readout. We continued from the same array state for 200 consecutive test samples, keeping all fitted weights and standardization parameters fixed. Washout discards the initial transient but does not establish that the influence of the initial state has vanished. At each test step, we supplied the true value $u(t)$ to predict $u(t+1)$. We did not feed predictions back as subsequent inputs. To test whether the array provided information beyond the current input, we used a baseline linear readout with $u(t)$ as its only feature. Both models used the same data split.

We did not use future targets to update the weights during testing. We allowed predictions to fall outside the training range. When plotting the saved data, we used the original fixed weights and removed the output clipping applied in the earlier plots. We did not repeat the measurements or refit the readout. The limits on the external field and control voltage remained in place. The experiment required $48 \times (10 + 100 + 200) = 14{,}880$ site updates, or 16,980 device calls including calibration. For each evaluation window, we define the normalized root mean square error (NRMSE) and its relative reduction as

$$NRMSE = \sqrt{\frac{\sum_{t \in W} [\hat{u}(t+1) - u(t+1)]^2}{\sum_{t \in W} [u(t+1) - \bar{u}_W]^2}} \tag{S136}$$

$$\eta = 100\% \times [1 - \frac{NRMSE_{RC+u}}{NRMSE_{u\ only}}] \tag{S137}$$

Here, $W$ is the evaluation window and $\bar{u}_W$ is the mean target value in that window. We calculated the normalization denominator separately for the training window, each of the two test subwindows and the full test window. The overall test NRMSE is therefore not the simple average of the two subwindow values. The quantity $\eta$ measures the relative reduction in NRMSE within the same window. It differs from both the reduction in normalized mean square error (NMSE) and classification accuracy.

We used ddof = 0 to calculate the target standard deviation. The data came from a single reservoir run, so the bar chart has no error bars for repeated experiments.

Panels a and b of Fig. 6 show the MG target curves, the prediction points obtained from the measured reservoir features and the linear baseline based on the current input alone. With the reservoir features and the current input, the NRMSE was 0.1271 for training and 0.1191 for the 200 test steps. The corresponding baseline values were 0.1610 and 0.1427. Relative to the baseline in each window, the NRMSE decreased by 21.1% during training and 16.6% during testing (Fig. 6c). For the first and last 100 test steps, the reservoir NRMSE values were 0.1258 and 0.1165, respectively. The corresponding baseline values were 0.1470 and 0.1427. The two test windows belong to one continuous sequence from a single device run and are not independent replicates.

For this data window and the fixed readout settings, the measured reservoir features provided predictive information beyond the current input. The readout includes spin flips and products of the spins and the external field. The improvement therefore reflects the combined effects of reservoir dynamics, nonlinear features and the direct input to the readout. It cannot be attributed solely to the hysteresis loop area or to the intrinsic memory of the device. We calculated the results with the original fixed weights, without clipping the outputs or averaging across device runs.

## Supplementary Table S1. Training and test NRMSE from a single MG experiment

| Evaluation window | Current input only | Reservoir + $u(t)$ | Relative reduction in NRMSE |
| --- | --- | --- | --- |
| Training (100 points) | 0.1610 | 0.1271 | 21.1% |
| First 100 test points | 0.1470 | 0.1258 | 14.4% |
| Last 100 test points | 0.1427 | 0.1165 | 18.4% |
| All 200 test points | 0.1427 | 0.1191 | 16.6% |

# Supplementary Note 5. Estimating of settling time

## S5.1 Estimating the settling time for time-division multiplexed

In time-division multiplexing, several logical p-bits share one physical Josephson junction. After a change in bias current, the state of the junction at the end of one time slot may affect the sample in the next slot. To quantify this effect, we compare the probabilities of obtaining an output of 1 at the same target bias for initial states 0 and 1.

We measure time from the instant the bias current reaches its target value and hold it constant thereafter. Let $\Delta t$ be the sampling interval and $S_n \in \{0,1\}$ the state after $n$ intervals. States 0 and 1 correspond to the zero-voltage and finite-voltage states, respectively. We assume a time-homogeneous two-state Markov chain. Let $N_i$ denote the number of intervals starting in state $i$ and $N_{ij}$ the number of these intervals ending in state $j$. For $i \neq j$, we estimate the one-step transition probability from consecutive samples as

$$q_{ij} = \frac{N_{ij}}{N_i} = \hat{\Gamma}_{ij}\Delta t, \qquad \hat{\Gamma}_{ij} = \frac{N_{ij}}{N_i \Delta t}. \tag{S138}$$

Here, $\hat{\Gamma}_{ij}$ is the measured effective transition rate. Let $p_j(n) = \Pr(S_n = 1 \mid S_0 = j)$ for $j = 0,1$. The law of total probability gives

$$p_j(n+1) = q_{01}\left[1 - p_j(n)\right] + (1 - q_{10})p_j(n). \tag{S139}$$

Subtracting the recursions for the two initial states gives

$$p_1(n+1) - p_0(n+1) = r[p_1(n) - p_0(n)], \qquad r = 1 - q_{01} - q_{10}. \tag{S140}$$

We define the residual influence of the initial state, $D_n$, as the absolute difference between the two conditional probabilities. Since $p_1(0) = 1$ and $p_0(0) = 0$, Eq. (S140) gives

$$D_n = |p_1(n) - p_0(n)| = |r|^n. \tag{S140}$$

For $0 < r < 1$, $D_n$ decreases monotonically with waiting time.

At a bias current of 520 nA and a sampling interval of 1 ms, the measured effective transition rates were $\hat{\Gamma}_{01} = 89.46\,\mathrm{s}^{-1}$ and $\hat{\Gamma}_{10} = 91.86\,\mathrm{s}^{-1}$. Equation (S138) gives $q_{01} = 0.08946$ and $q_{10} = 0.09186$, so $r = 0.81868$. Table A1 shows the estimated residual influence at a bias current of 520 nA for waiting times from 10 to 100 ms. The table lists estimates every 10 ms. The sampling interval used in the calculation remains 1 ms.

**Table A1. Residual influence of the initial state at a bias current of 520 nA**

| Waiting time (ms) | Residual influence (%) |
| --- | --- |
| 10 | 13.53 |
| 20 | 1.829 |
| 30 | 0.2474 |
| 40 | 0.03346 |
| 50 | $4.526 \times 10^{-3}$ |
| 60 | $6.121 \times 10^{-4}$ |
| 70 | $8.279 \times 10^{-5}$ |
| 80 | $1.120 \times 10^{-5}$ |
| 90 | $1.515 \times 10^{-6}$ |
| 100 | $2.048 \times 10^{-7}$ |

# Supplementary References